\documentclass[manuscript]{aastex701}
\newcommand{\au}{au}
\newcommand{\cmcube}{$\rm cm^{-3}$}

\newcommand{\Alfvenic}{Alfv\'{e}nic}

\newcommand{\fce}{\textit{f\textsubscript{ce}}}
\newcommand{\fpi}{\textit{f\textsubscript{pi}}}
\newcommand{\fpe}{\textit{f\textsubscript{pe}}}
\newcommand{\flh}{\textit{f\textsubscript{lh}}}
\newcommand{\fuh}{\textit{f\textsubscript{uh}}}
\newcommand{\nelc}{\textit{n\textsubscript{e}}}
\newcommand{\rsun}{R\textsubscript{s}}
\newcommand{\insitu}{in situ}
\newcommand{\typetwo}{Type II}
\newcommand{\typethree}{Type III}
\newcommand{\zmode}{Z-mode}

\shorttitle{PSP E15 ICME: Unique Langmuirs}

\begin{document}

\title{Unique Langmuir Waves in Parker Solar Probe Observations Within an Interplanetary Coronal Mass Ejection at 49 \rsun}

\author[orcid=0000-0002-3228-690X,sname=Hanson,gname=Elizabeth]{E. L. M. Hanson}
\affiliation{School of Physics and Astronomy, University of Minnesota -- Twin Cities}
\email[show]{hans1775@umn.edu}

\author[orcid=0000-0002-3805-320X,gname=Cynthia,sname=Cattell]{Cynthia Cattell}
\affiliation{School of Physics and Astronomy, University of Minnesota -- Twin Cities}
\email{cattell@umn.edu}

\begin{abstract}


Parker Solar Probe (PSP) encountered a quasiparallel interplanetary shock
near 0.23 \au \ (49 solar radii, or \rsun) during Encounter 15.
The shock was followed by an interplanetary coronal mass ejection (ICME).
Waveform captures from the PSP FIELDS Time Domain Sampler (TDS) reveal two types of Langmuir
waves during the ICME.
Analysis of the Langmuir peak frequencies yields the electron density,
which is otherwise unavailable during much of the event.
Many frequency-dispersed Langmuir (FDL) waves exhibited unexpected drift in frequency over a few ms,
consistent with density changes that sometimes exceeded a factor of 5 within 5 ms.
For the first time, we show evidence for rapid density changes that cannot be
measured with current plasma instrumentation.
Narrowband Langmuir (NBL) waves were also recorded, often with
rotating polarization and with envelopes modulated at rates between $\sim$1 kHz and $\sim$20 kHz,
likely corresponding to the Doppler-shifted proton plasma frequency.
Companion peaks matching the modulation frequency, and Langmuir peaks split by the modulation frequency,
are often seen in the FFT spectra,
indicative of electrostatic decay instabilities and/or three-wave interactions.
A brief interval of especially intense NBLs, accompanied by broad electromagnetic power near 1kHz,
occurred at 14:15, at which time a \typethree \ radio burst coincided with the electron plasma
frequency, consistent with local generation.
We also show a rare \insitu \ observation of \zmode \ waves undergoing electrostatic decay.

\end{abstract}




\section{Introduction} \label{sec:intro}

Langmuir waves in plasma arise when an electron beam alters the electron velocity distribution function,
creating a region of positive slope where Landau resonance may occur \citep{briand_2015}.
Numerous observational studies in the heliosphere have demonstrated an association between Langmuir waves and
interplanetary (IP) shocks \citep[e.g.][]{gurnett_1979, wilson3_2007, pulupa_2010, cohen_2020, cattell_2025},
planetary bow shocks \citep[e.g.][]{gurnett_1981, kellogg_1996},
and \typetwo \ and \typethree \ radio bursts \citep[e.g.][]{gurnett_anderson_1976, lin_1981, bale_1999, pulupa_2008}.
Recent studies have also explored the relationship between Langmuir waves and magnetic holes in the solar wind
\citep{boldu_2023, liu_2025}.
Closely related to the electrostatic Langmuir mode is the slow extraordinary or \zmode \ wave,
which has a finite electric field component perpendicular to the quasi-static magnetic field
\citep{krauss_varban_1989}
and has been observed in regions where Langmuirs may also occur
\citep{bale_1998,graham_cairns_2013,larosa_2022}.

Electrostatic decay (ESD), whereby a Langmuir wave decays into an ion acoustic and daughter Langmuir wave,
may be recognized in observations by the simultaneous appearance of two peaks near the electron
plasma frequency \fpe \ and an ion acoustic wave whose frequency matches the difference between the
two Langmuirs.
\citet{thejappa_2003} provided evidence of Langmuir waves undergoing ESD
at large radial distances ($\sim$5 \au) in the solar wind, measured by Ulysses.
Evidence of ESD in other solar wind regimes was shown in a study simulating Langmuir waves driven by
electron beams and subject to limited backscattering \citep{graham_2013}.
The authors compared analytical models to
high-resolution STEREO observations and found good agreement in \typethree \ solar radio bursts.
Another study of STEREO wave observations in \typethree \ bursts showed
evidence of ESD processes involving Langmuir/\zmode \ waves with significant magnetic field components
perpendicular to the quasi-static field \citep{graham_cairns_2013}.
Both studies showed observations of double spectral peaks near the local electron plasma frequency;
the split between the Langmuir peaks was consistent with the frequency of Doppler-shifted ion acoustic waves.
Later research into STEREO Langmuir wave observations associated with \typethree \ solar radio bursts has also demonstrated
that the wave characteristics, which included simultaneous Langmuirs at nearly matching frequencies and ion acoustic modes
whose frequency matched the difference between the Langmuirs, support an interpretation of ESD
\citep{thejappa_macdowall_2020_decay,thejappa_macdowall_2021}.
A subsequent study of STEREO wave observations provided evidence
of ESD upstream of an IP shock driven by an interplanetary coronal mass ejection (ICME) \citep{thejappa_2022}.
Recent work has identified \zmode \ waves in the solar wind, including during a \typethree \ radio burst,
in Parker Solar Probe electric and magnetic wave data,
after careful removal of noise from the search-coil magnetometer (SCM) measurements \citep{larosa_2022}.
We will show two examples of \zmode \ waves with amplitudes so large that the magnetic component
is visible even without applying background subtraction methods.
(See Figures \ref{fig:nbl_141544_844_full}-\ref{fig:nbl_141544_844_65to97}
and \ref{fig:nbl_151800_200_basic}-\ref{fig:nbl_151800_200_spliced_ffts}
in Section \ref{subsec:nbls}.)

Near Earth, Langmuir waves and \zmode \ waves are frequently found
close to the boundary of the electron foreshock and the quiet solar wind
\citep[e.g.][]{kellogg_1996,bale_1998,bale_2000,sigsbee_2004}.
The waves in this case are
believed to form as a result of electron beams reflecting back along the interplanetary magnetic field lines tangent
to the front of the terrestrial bow shock.
Cluster observations have provided evidence of that Langmuir waves may
undergo nonlinear decay in this region, generating electron acoustic and ion acoustic waves
\citep{soucek_2005}.
In a statistical study of Langmuir waves in Cluster foreshock measurements, a variety of wave
interactions were present, including ESD \citep{sigsbee_2010}.

\citet{ergun_2008} combined theory and STEREO observations to propose
that some Langmuir waves in the solar wind may be eigenmodes occurring within density cavities.
Building on this work, \citet{malaspina_ergun_2008} took advantage of
STEREO's three-dimensional electric field measurements in a statistical study of 1901 events.
They found that although the bulk of their observations could be classified as one-dimensional,
a sizeable fraction ($\sim$25\%) exhibited complex two- or three-dimensional behavior,
indicating significant wave electric field components transverse to the quasi-static magnetic field.

High time resolution wave observations from STEREO were used to survey wave modes
in the vicinity of interplanetary (IP) shocks \citep{cohen_2020}.
One of the electostatic wave modes described in the study had frequencies near the ion plasma frequency (\fpi)
that drifted up or down, with differences of $\sim$1.2 kHz or factors as high as $\sim$7 in frequency,
on timescales of $\sim$ tenths of a second or less.
Recent work describes Parker Solar Probe (PSP) observations of ion acoustic waves whose frequencies
drift rapidly down, or sometimes up, over very short timescales \citep{malaspina_2024}.
Comparison to theory \citep{ergun_2024}
concluded that the waves could have been generated by proton beams that were impulsively accelerated.
The ion acoustic waves reported by \citet{malaspina_2024}
are similar to the frequency-dispersed Langmuir (FDL) waves we will present in this paper.
(See panels (a) and (b) of Figure \ref{fig:lang_overview} for representative examples,
or Section \ref{subsec:fdls}.)

The PSP mission \citep{fox_2016,fox_mccomas_2016},
launched in 2018 into a highly eccentric heliocentric orbit,
provides high-quality, high-cadence measurements of fields and particles at a range of distances, as low as $\sim$10 solar
radii, or \rsun \ ($\sim$0.05 \au).
We utilize high time resolution waveform captures (WFCs) from the FIELDS Time Domain Sampler \citep[TDS;][]{bale_2016_fields}
to study Langmuir waves occurring during an ICME observed in Encounter 15 when the spacecraft was traversing radial
distances between $\sim$49 and $\sim$44 \rsun \ ($\sim$0.23 and $\sim$0.20 \au). This remarkable event has been well-studied.
For a detailed description of the shock properties measured at PSP, see \citet{jebaraj_2024_ipshock}.
The shock and energetic particle enhancements were measured by a fleet of inner-heliospheric and $\sim$1 \au \
spacecraft over a large range of longitudes \citep{dresing_2025,wijsen_2025}, including many missions
lacking a direct view of or strong magnetic connection to the likely solar source of the event.
The evolution of shock parameters that can be deduced from imaging
measurements was compared to the \insitu \ observations by \citet{chiappetta_2026}, and
\citet{giacalone_2026} have performed simulations to investigate possible sources
of higher-energy protons observed at the ICME-driven shock.
In this paper, we focus on PSP observations of Langmuir waves within the ICME itself.

In Section \ref{sec:data}, we describe the PSP instrumentation and \insitu \ measurements used for our analysis.
Section \ref{sec:observations} begins with a brief overview of the IP shock and ICME.
Frequency-dispersed Langmuirs (FDLs) are discussed in Section \ref{subsec:fdls},
in which we show a selection of the TDS bursts and discuss the rapid
frequency changes seen in the Langmuir waves captured therein.
Narrowband Langmuirs (NBLs) in Section \ref{subsec:nbls},
and the statistics of FDLs and NBLs are briefly presented in Section \ref{subsec:stats}.
In Section \ref{sec:summary}, we discuss the results and present a summary of our conclusions.

\section{Data} \label{sec:data}

The most important PSP dataset for our study consists of the higher-frequency WFCs gathered by the
Time Domain Sampler (TDS) of the FIELDS instrument \citep{bale_2016_fields}.
There are two types of WFCs:
a longer-duration, lower-cadence data product from the Digital Fields Board
\citep[DFB;][]{malaspina_2016_fields_dfb}
and a shorter-duration, higher-cadence data product from the TDS. Because of their different sampling
frequencies and burst durations, these two WFC products cover different physical frequency ranges.
Here, we focus on the TDS bursts, covering $\sim$60 Hz – 960 kHz during this event. What wave modes are
measurable depends on the local plasma conditions, which may vary considerably over the course of PSP's
highly elliptical orbit.
During the ICME of 2023-03-13, the TDS frequency range was sufficient to capture signatures ranging from
the lower hybrid (\flh) and ion plasma (\fpi) frequencies, through the electron cyclotron (\fce)
frequency, and beyond the electron plasma (\fpe) and upper hybrid (\fuh) frequencies.

The TDS bursts contain different variables depending upon the data collection mode of the instrument.
WFCs available from the TDS during our event consist of voltage differences V3-V4 and V1-V2 and one
component from the SCM. The SCM signal was often dominated by instrumental noise.
Obtaining electric field amplitudes requires the effective distance between pairs of probes,
which is not a trivial parameter to obtain.
For the sake of simplicity, we use the antenna length of 3.3 m given by \citet{page_2022_psp_antenna_length}.
Throughout this paper, we display wave electric field data in the coordinate system
of the antennas. Note that the antenna pairs deviate from orthogonality by a small amount
\citep{bale_2016_fields}, about 5$^\circ$
(\href{https://fields.ssl.berkeley.edu/2020/10/release-notes-for-psp-fields-release-5-1/}{PSP FIELDS Release Notes}).

In addition, we use the quasi-static magnetic field data from the FIELDS fluxgate magnetometer
\citep[FGM;][]{bale_2016_fields}.
Plasma distributions and moments are provided by the Solar Wind Electrons,
Alphas, and Protons \citep[SWEAP;][]{kasper_2016_sweap} instrument,
specifically SPAN-e for electrons
\citep{whittlesey_2020_sweap_span_elc} and
SPAN-i for ions \citep[SPI;][]{livi_2022_sweap_span_ion}.
(Ion data from the Solar Probe Cup \citep[SPC;][]{case_2020_sweap_spc}
are most valuable at radial distances far beyond our event.)
However, plasma distributions and moments are not readily available
during this event because the plasma was not well captured during the ICME.
An alternative determination of the core electron density
and temperature is obtained from the Quasi-Thermal Noise
\citep[QTN;][]{moncuquet_2020} measurements from the Low-Frequency Receiver (LFR),
part of the FIELDS Radio Frequency Spectrometer \citep[RFS;][]{pulupa_2017_fields_rfs}.

Steady, narrowband noise often appears at 150kHz and its harmonics in the TDS voltage measurements;
it is usually easy to recognize in spectral data products. Special caution is also necessary when
interpreting WFC results during periods of close alignment between the solar wind bulk velocity and the
magnetic field vector \citep{malaspina_2022_psp_wake_waves,tigik_2022_psp_wake_waves},
as it has been shown that electrostatic waves near \fce \ and its harmonics may be induced by
interactions between the spacecraft body and the local plasma.
The solar wind ion distributions were beyond the energy range of the SWEAP instrumentation
for the bulk of the event, so the solar wind velocity was not well measured.
Thus, we cannot be sure of the angle between the solar wind velocity and the quasi-static magnetic field.
However, waves at \fce \ and its harmonics are easily recognized in the data,
so the lack of accurate solar wind velocity measurements does not impact our study.

Wavelet spectra can be examined with \href{https://autoplot.org/}{Autoplot} \citep{faden_2010_autoplot},
which has a digitizing tool that can be used to select visual features of interest,
identify the key frequencies, and compute corresponding characteristic frequencies (e.g. plasma frequencies
and upper and lower hybrid frrequencies) and electron density.
Similar functionality was previously developed for the study of \citet{sulaiman_2021}.
All TDS bursts with sufficiently clear Langmuir wave observations in the wavelets were analyzed with this tool,
resulting in estimates of time-dependent electron density and characteristic frequencies.
A small number of bursts were omitted because they were dominated by non-Langmuir waves, by noise, or by dust spikes.
The resultant average values of \fpe \ are included as reference lines in the FFT panels of
TDS plots throughout the paper. However, the frequency resolution of the FFTs
greatly exceeds that of the wavelets, and thus \fpe \ reference lines may not line up perfectly
with the Langmuir peak in FFT panels.

Throughout this paper, we will cite values of \fpe \ and electron density \nelc \
obtained from the Autoplot digitizer analysis.
For the NBL examples, providing the mean value of \nelc \ is adequate.
However, it is much less meaningful in the case of the FDLs,
where the rising or falling values of \fpe \ indicate corresponding variations in \nelc.
In lieu of the mean, minimum, or maximum values of \nelc \ for the FDLs, we will instead offer
the values corresponding to the 5th and 95th percentiles,
in order to convey the magnitude of the density change without undue influence from noise.
In particular, the ratio of the the 95th to 5th percentile values of \nelc \ helps
to convey the magnitude of the density change over the duration of a packet or TDS burst.

Throughout the event, the quasi-static magnetic field is often directed out of the
electric field antenna plane by large angles, limiting the capability of the FIELDS instrument
to measure wave signals parallel to the quasi-static field.
In Figures \ref{fig:icme_overview} and \ref{fig:hgrams}, we show the total electric field
measured in the antenna plane
$|E| \equiv E_{meas} = \sqrt{E_{12}^2+E_{34}^2}$,
where $E_{12}$ and $E_{34}$ are the electric field components measured
by antenna pairs 1\&2 and 3\&4, respectively,
and we neglect the antenna pairs' small deviation from orthogality.
Assuming parallel polarization, the Langmuir wave electric fields could be as high as
$E_{max} = E_{meas} / \cos{\theta_B}$,
where $\theta_B$ is the angle of the quasi-static magnetic field out of the plane.
The value of $E_{max}$ must be understood to represent an upper bound,
as prior studies have suggested that Langmuir waves may include small
perpendicular electric field contributions \citep{malaspina_ergun_2008},
or that the small magnetic components of \zmode \ waves may be difficult to measure
\citep{larosa_2022}.

\section{Observations}\label{sec:observations}

\begin{figure*}[ht!]
  \plotone{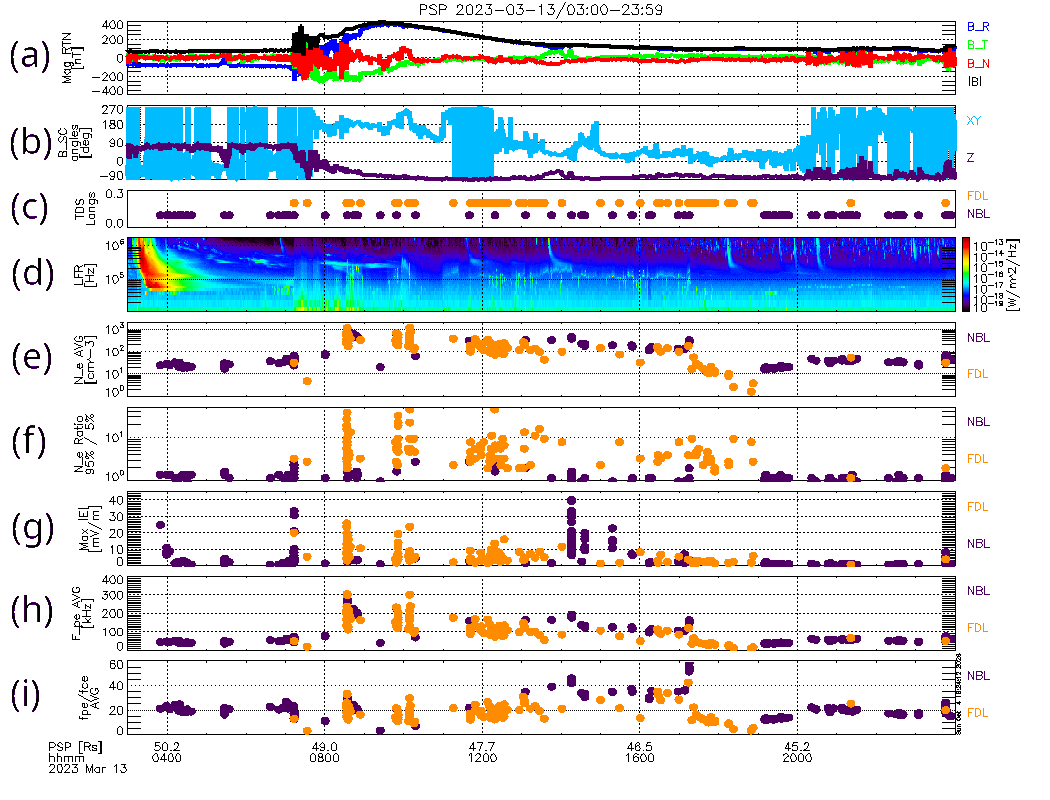}
  \caption{Overview of the ICME during 03:00 to 23:59 on 2023-03-13. Panel (a) presents the magnetic field
    vector (RTN) and magnitude. Panel (b) shows the magnetic field vector angles in the electric field antenna plane
    (represented by the spacecraft XY component) and away from
    the Sun-Earth line (spacecraft Z component). Panel (c) shows vertically-stacked/color-coded indicators
    of Langmuir wave types observed in TDS bursts: narrowband (NBL, purple) below and frequency-dispersed
    (FDL, orange) above. Panel (d) shows the low-frequency receiver (LFR) radio spectrum of the FIELDS RFS instrument.
    Panels (e-i) present selected results from the Autoplot digitizer analysis: mean electron density (e),
    ratio of 95th to 5th percentile electron density values (f), maximum magnitude of the electric field signal
    during the Langmuir wave (g), electron plasma frequency \fpe \ (h), and ratio of the electron plasma and electron
    cyclotron frequencies, $\fpe / \fce$ (i). The radial position of the spacecraft in \rsun \ is shown along the bottom of
    the x-axis, just above the time stamps.
  \label{fig:icme_overview}}
\end{figure*}

Figure \ref{fig:icme_overview} presents an overview of the IP shock and ICME observed on 2023-03-13
during the inbound pass of Encounter 15.
The IP shock occurred near 07:13, when PSP was located near $\sim$0.23 AU ($\sim$49 Rs).
This shock was analyzed previously by \citet{jebaraj_2024_ipshock},
who supplemented the SWEAP data with high-energy particle observations from ISOIS \citep{mccomas_2016_isois}
in order to obtain a complete description of the shock properties.

We have classified all TDS bursts on 2023-03-13 from 03:00 (upstream of the IP shock) to 23:59.
During this time, the PSP spacecraft radial distance decreased from 50.5 to 43.9 \rsun \
(0.23 to 0.20 \au).
The Langmuir wave identifications are included as color-coded symbols in panel c
of the summary data in Figure \ref{fig:icme_overview}.
Figure \ref{fig:icme_overview}.a shows the magnetic field vector (RTN coordinates) and magnitude.
Figure \ref{fig:icme_overview}.b shows the angle of the magnetic field (spacecraft coordinates),
where the light blue trace indicates the clock angle within the electric field antenna plane
while the purple trace shows the angle of the magnetic field out of the antenna plane.
This latter angle is often very far from 0$^\circ$, limiting the capability of the FIELDS antennas
to capture parallel electric field signals.
Figure \ref{fig:icme_overview}.c shows simple indicators of when TDS bursts were measured that
contained FDLs (orange points) or NBLs (purple points).
Figure \ref{fig:icme_overview}.d shows the radio spectrum from the FIELDS RFS low-frequency receiver (LFR).
A large \typethree \ radio burst between $\sim$ 03:00 and 05:00 precedes the IP shock and ICME.
Smaller \typethree \ bursts occur intermittently for the rest of the event.
Power at \fpe \ due to the Langmuirs is often visible in this panel.
Figure \ref{fig:icme_overview}.e presents the mean electron density
estimated from the frequency of the Langmuir waves.
The values upstream of the IP shock vary somewhat but remain above 10 \cmcube \ and well below 100 \cmcube.
A comparably steady state is attained after 19:00, when the vast majority of the FDLs have passed.
The highest densities occur between 08:00 and 11:00 and may exceed 1000 \cmcube.
Densities above 100 \cmcube \ continue to occur until after 15:00.
Figure \ref{fig:icme_overview}.f shows the ratio of 95th to 5th percentile values of electron density,
demonstrating how the densities associated with FDLs may be subject to large changes.
Figure \ref{fig:icme_overview}.g shows the largest value of the measured electric field $E_{meas}$
in the antenna plane during each Langmuir packet.
Electric fields measured during FDLs could exceed 20 mV/m,
but the highest values were associated with NBLs.
These exceeded values of 30 mV/m in the vicinity of the IP shock
and during the \insitu \ \typethree \ radio burst $\sim$14:15.
Figure \ref{fig:icme_overview}.h shows the average values of \fpe on a linear scale.
Figure \ref{fig:icme_overview}.i shows the ratio $f_{pe}/f_{ce}$,
which provides an indication of the relative strength of the quasi-static magnetic field
and its influence on the particle dynamics.
The preponderance of values exceeding 10 demonstrates that the plasma regime is weakly magnetic.

\begin{figure*}[ht!]
  \plotone{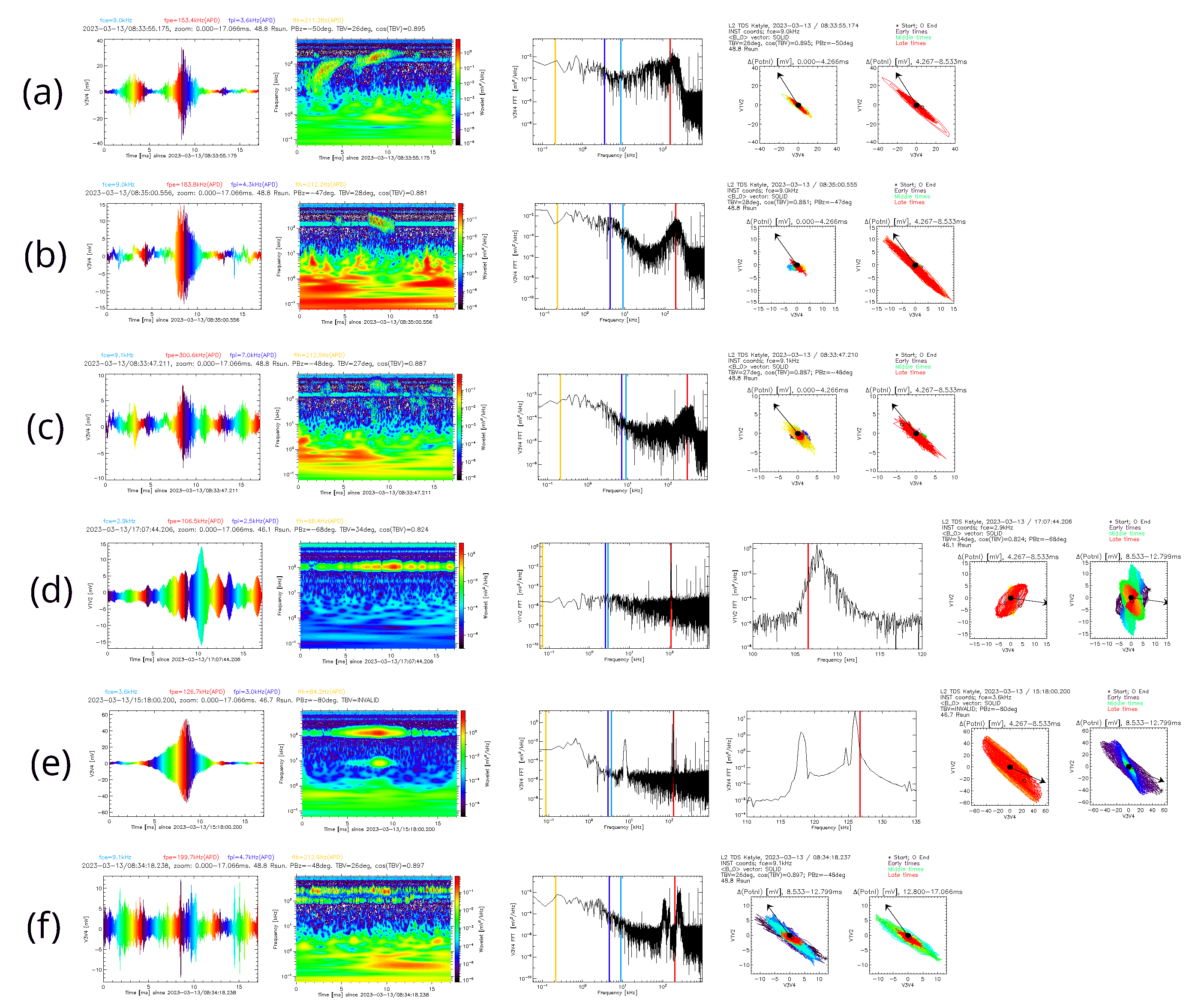}
  \caption{Representative examples of the Langmuir waves in this study:
    (a) ascending-tone FDL; (b) descending-tone FDL;
    (c) Langmuir with rapidly jumping and drifting frequencies, categorized as an FDL;
    (d) NBL with a modulated envelope but no visible lower-frequency companion wave
     nor splitting of the Langmuir's FFT peak;
    (e) NBL with a companion wave at $\sim$8 kHz and a corresponding split in the Langmuir's FFT peak;
    and
    (f) \insitu \ observation of a \typethree \ radio burst with \fpe \ and 2\fpe.
    Each row presents the following data products for one component of the antenna-plane electric field:
    waveform; wavelet with a logarithmic frequency scale; full FFT with a logarithmic frequency scale; and
    two hodogram panels, each exhibiting one quarter of the TDS time scale.
    In addition, rows (d) and (e) include a linear-scale FFT zoomed in around the Langmuir peak,
    before the hodograms.
    Note that waveforms and hodograms are rendered with matching chronological color gradients
    in order to facilitate tracking of time-dependent effects.
    We show only two hodogram panels in the interests of conserving space.
    Vertical lines in the FFTs indicate the electron cyclotron frequency
    (\fce; light blue) computed from the quasi-static magnetic field,
    the average electron plasma frequency (\fpe; red) estimated using the Autoplot digitizing tool, and
    the corresponding proton plasma frequency (\fpi; dark blue) and
    lower hybrid frequency (\flh; gold) derived from \fpe.
    The upper hybrid frequency (\fuh) is omitted because it is nearly the same as \fpe \ during the event.
  \label{fig:lang_overview}}
\end{figure*}

Figure \ref{fig:lang_overview} summarizes the rich variety of
Langmuir waves found in PSP data during the 2023-03-13 ICME:
(a) ascending-tone FDL, (b) descending-tone FDL, (c) rapidly jumping FDL,
(d) modulated NBL with little or no other wave activity,
(e) modulated NBL with clear splitting in the Langmuir peak and a companion wave at the split frequency,
as expected for three-wave decay, and
(f) an \insitu \ observation of a \typethree \ radio burst \ at \fpe \ and 2\fpe.
Comparing the hodograms of the three FDL examples (Figure \ref{fig:lang_overview}.a-c)
to those of the NBLs (Figure \ref{fig:lang_overview}.e-f)
demonstrates that the FDL electric fields are reasonably well polarized
with the projection of the quasi-static magnetic field,
whereas the polarization of the NBLs may shift (rotate) gradually or suddenly.
The example in Figure \ref{fig:lang_overview}.e is discussed in more detail
in Section \ref{subsec:nbls}.

The frequency-dispersed Langmuirs (FDLs, orange symbols) of interest
are primarily seen in brief clusters starting at $\sim$08:33,
but isolated examples are observed throughout day.
Narrowband Langmuir waves (NBLs, purple symbols) occur throughout the entire event.
PSP was sampling within the magnetic obstacle,
as defined by \href{https://helioforecast.space/icmecat}{ICMECAT}
\citep{moestl_2017_helio4cast,moestl_2020_helio4cast,moestl_2026_helio4cast},
during 07:49 to 14:12, just prior to the observation of the most
intense modulated NBLs, \insitu \ \typethree \ radio burst generation, and signatures of ESD around 14:15.
Another shock that occurred at 23:45:40 was accompanied by a cluster of NBLs and one FDL;
A summary of the properties of this shock is provided in the Appendix \ref{apdx:baby_shock}.

\subsection{Frequency-Dispersed Langmuirs (FDLs)} \label{subsec:fdls}

\begin{figure*}[ht!]
  \plotone{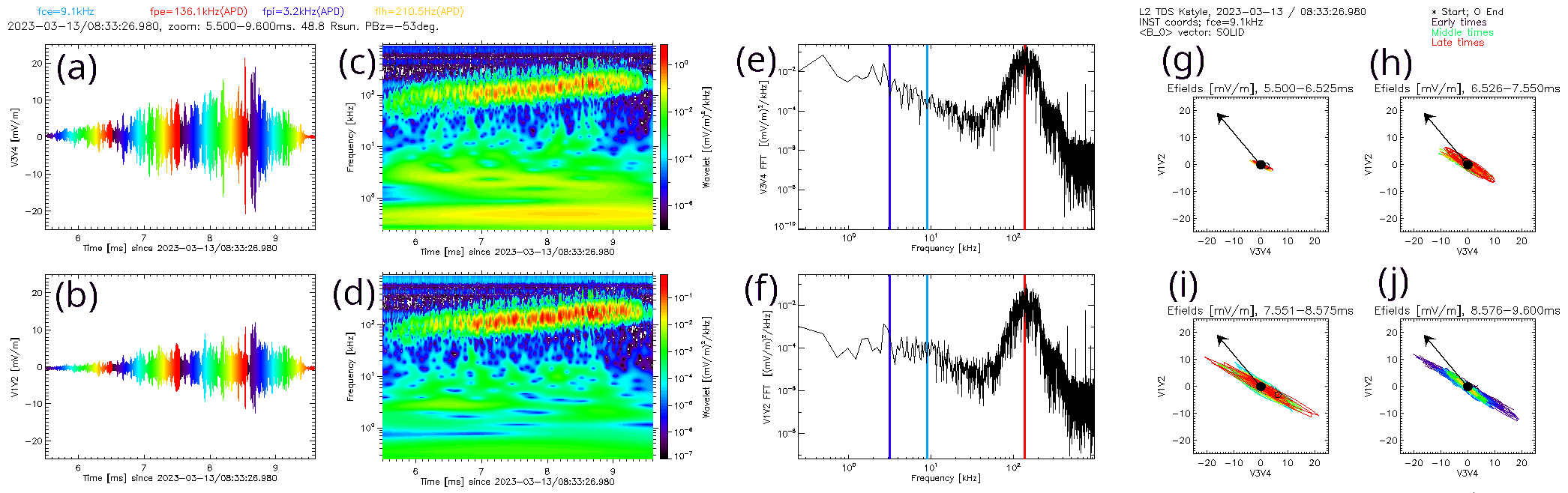}
  \caption{TDS burst capturing the first FDL recorded during the ICME. This burst is an example of an
    ascending-tone packet. Panels shown: electric potential waveforms (a-b), wavelets (c-d), FFTs (e-f),
    and four hodograms evenly dividing the time range of the packet (g-j). Data is shown only for the
    duration of the Langmuir packet, 5.5-9.6 ms from the start of the burst. Characteristic frequencies
    are marked by vertical lines in the FFTs: \fpi$\sim$3 kHz (dark blue), \fce$\sim$9.1 kHz (light blue), and average
    \fpe$\sim$136 kHz (red; $\sim$230 \cmcube). The quasi-static magnetic field projection in the PSP heat shield plane
    is indicated by a solid black arrow in the hodogram panels (g-j).
  \label{fig:fdl_083326_980}}
\end{figure*}

One of the first FDLs during this event was recorded when the PSP spacecraft was at a radial distance of 48.8 \rsun,
$\sim$80 minutes after the passage of the IP shock and $\sim$43 minutes after Helio4Cast identifies the beginning of the ICME
magnetic obstacle. The electric field timeseries (panels a-b) and corresponding wavelets (panels c-d),
FFTs (panels e-f), and hodograms (panels g-j) are shown in Figure \ref{fig:fdl_083326_980}.
The FDL occurs in a well-defined packet in both electric field components between
$\sim$5.5-9.5 ms after the start of the burst.
The wavelet plots show that
the frequency rises at a fairly steady rate throughout the duration of the packet;
because the scale is logarithmic, the total frequency change is nearly an order of magnitude
over the duration of the packet.
There was no matching signal in the search-coil magnetometer data (not shown).
The 5th and 95th percentile values of the density derived from the
Langmuir wave frequency are $\sim$70 \cmcube \ and $\sim$400 \cmcube, respectively.
The maximum electric field magnitude measured in the antenna plane was
$E_{meas}=\sqrt{E_{12}^2+E_{34}^2}\sim$24 mV/m.
The peaks in the FFT spectra are broad,
which is unsurprising given the drifting of the frequencies during the averaging time range.

All hodogram panels (g-j) show V3-V4 in the x-axis and V1-V2 in the y-axis, with each panel showing one quarter of the
subset time range (i.e. $\sim$1 ms each). The waveforms and hodograms have been drawn with a matching color gradient to
facilitate matching timeseries points to hodogram points; early times are shown in black flowing to violet and blue,
while later times brighten to orange and then scarlet. Each hodogram panel (g-j) runs through an entire spectrum from
dark violet to red, such that each timeseries panel (a-b) passes through the color gradient four times. This color scheme
is used throughout the paper. The wave polarization is linear and somewhat aligned to the magnetic field direction.
The quasi-static magnetic field itself points significantly out of the electric field antenna plane during this event, by an
angle of about 52$^\circ$. Thus, assuming that these electrostatic waves are primarily aligned to the quasi-static field, as
expected for Langmuir waves, the full electric field amplitude would be $\sim$44 mV/m.

\begin{figure*}[ht!]
  \plotone{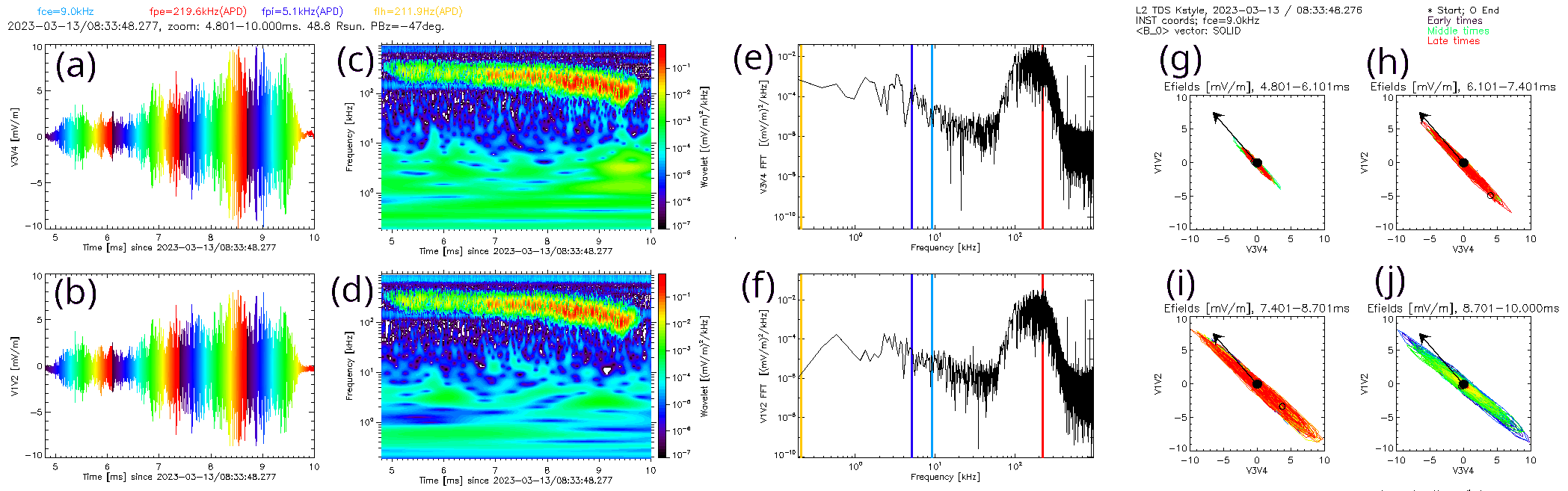}
  \caption{Descending-tone FDL. Data is shown during a time range 4.8-10.0ms from the start of the TDS burst.
    The panel layout is the same as Figure \ref{fig:fdl_083326_980}.
    Characteristic frequencies: \flh$\sim$0.21kHz (gold), \fpi$\sim$5kHz
    (dark blue), \fce$\sim$9kHz (light blue), and average \fpe$\sim$219kHz (red; $\sim$600 \cmcube).
  \label{fig:fdl_083348_276}}
\end{figure*}

The frequencies of the FDLs were also observed to decrease in some cases. A clear example of a descending-tone
FDL is shown in Figure \ref{fig:fdl_083348_276}, which has the same layout as Figure \ref{fig:fdl_083326_980}.
For the TDS burst in Figures \ref{fig:fdl_083348_276},
the wave packet has comparable shape and duration ($\sim$5ms) compared to the event of Figure \ref{fig:fdl_083326_980}.
The maximum electric field magnitude measured was $\sim$13 mV/m.
The falling frequencies yielded 95th and 5th percentile density values of 1300 \cmcube \ and 170 \cmcube.

The hodogram panels of Figure \ref{fig:fdl_083348_276}g-j indicate that this wave is nearly aligned with the
quasi-static magnetic field projection in the antenna plane throughout the duration of the wave packet.
The quasi-static field is still directed significantly out-of-plane, at an angle of 47$^\circ$;
thus, the full electric field amplitude could be as high as $\sim$19 mV/m for a wave
aligned along the magnetic field.

\begin{figure*}[ht!]
  \plotone{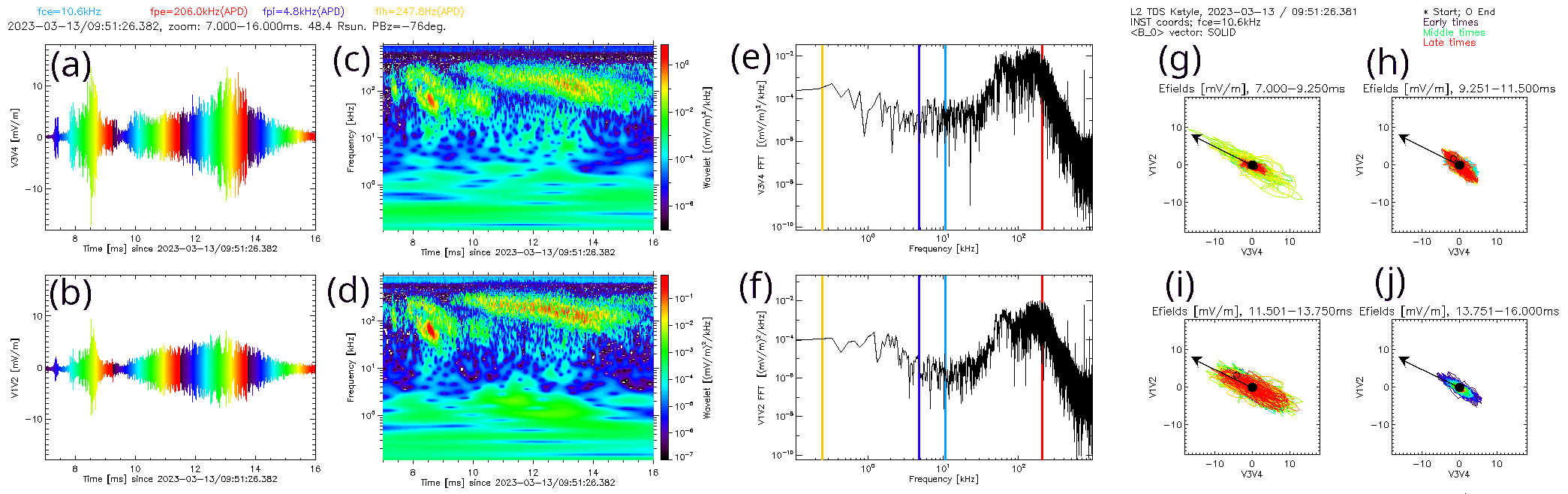}
  \caption{A complex group of descending-tone FDL packets, concentrated between 7 ms and 16 ms from the start
    of the TDS burst. The panel layout is the same as Figure \ref{fig:fdl_083326_980}.
    Characteristic frequencies: \flh$\sim$0.25kHz (gold),
    \fpi$\sim$5kHz (dark blue), \fce$\sim$11kHz (light blue), and average \fpe$\sim$206kHz (red; $\sim$530 \cmcube).
  \label{fig:fdl_095126_381}}
\end{figure*}

A more complex example of descending-tone FDLs is presented in Figure \ref{fig:fdl_095126_381},
using the same layout as Figure \ref{fig:fdl_083326_980}.
Here, the wave packets in the electric field channels overlap in time.
Two particularly large-amplitude packets can be identified
from $\sim$8-9.5 ms and $\sim$9.5-16 ms in Figure \ref{fig:fdl_095126_381}a-b.
The highest electric field magnitude observed was $\sim$19 mV/m.

The wavelets in Figures \ref{fig:fdl_095126_381}d-e highlight the evolving frequencies of the Langmuir packets.
The frequency of the first packet drops more quickly, starting around 100-300 kHz (120-1100 \cmcube) and ending
near 30-100 kHz (11-120 \cmcube).
The spread in frequency for this packet is also broader throughout its duration.
The second packet begins near 200-300 kHz (500-1100 \cmcube) and falls to 50-100 kHz (30-120 \cmcube).
Overall, 95th and 5th percentile density values were computed to be $\sim$1100 \cmcube \ and $\sim$50 \cmcube, respectively.
The FFTs spanning both packets in Figures \ref{fig:fdl_095126_381}e-f exhibit broad
($\sim$40-300 kHz, or $\sim$20-1100 \cmcube) peaks and consist of two overlapping signals.
The hodograms panels in Figures \ref{fig:fdl_095126_381}g-j indicate that the observed wave activity is fairly well aligned with the
projection of the quasi-static magnetic field in the antenna plane throughout the duration of both packets, but the
quasi-static magnetic field is directed out of the plane at a large angle of 76$^\circ$, meaning that the maximum
electric amplitude could be as high as $\sim$93 mV/m.

\begin{figure*}[ht!]
  \plotone{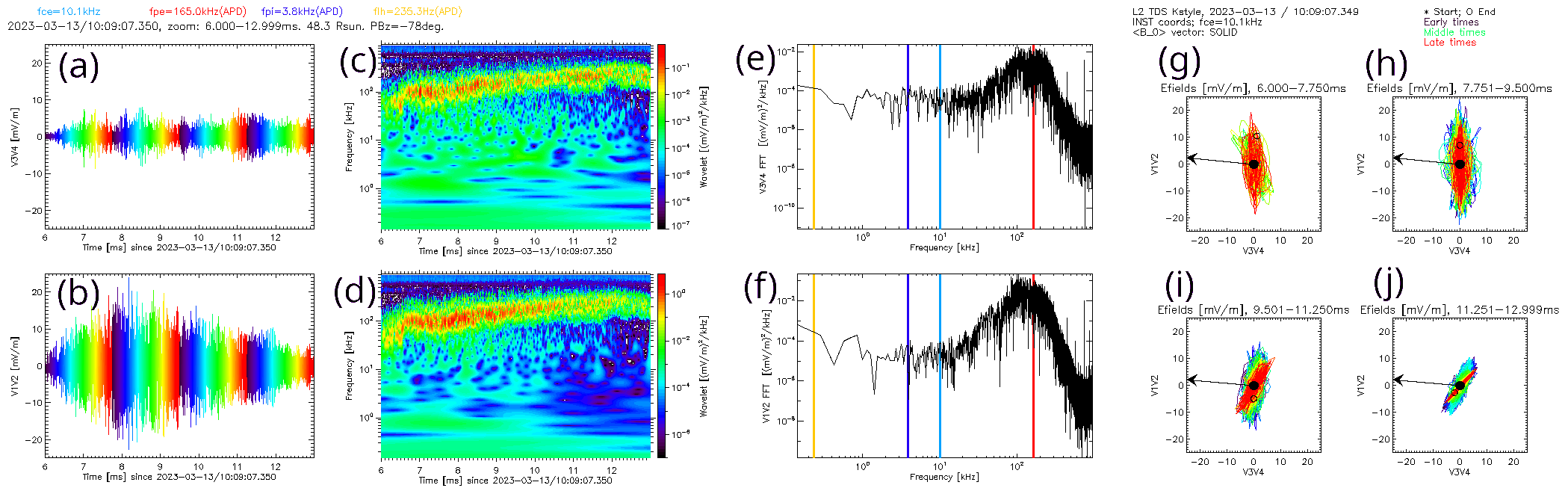}
  \caption{Ascending-tone FDL. The panel layout is the same as Figure \ref{fig:fdl_083326_980}.
    Characteristic frequencies: \flh$\sim$0.24kHz (gold), \fpi$\sim$4kHz (dark blue),
    \fce$\sim$10kHz (light blue), and average \fpe$\sim$165kHz (red; $\sim$340 \cmcube).
  \label{fig:fdl_100907_349}}
\end{figure*}

A longer-lasting example is presented in Figure \ref{fig:fdl_100907_349},
in the same layout as Figure \ref{fig:fdl_083326_980}.
During this ascending-tone FDL,
the measured electric field magnitude reached values as high as $\sim$24 mV/m
(see the timeseries waveforms in Figure \ref{fig:fdl_100907_349}a-b).
As seen in the wavelets of Figures \ref{fig:fdl_100907_349}d-e,
the frequencies begin between about 20-70 kHz (5-60 \cmcube) at $\sim$5-6 ms and
rise to 100-400 kHz (120-2000 \cmcube) by the time the packet ends $\sim$13 ms.
The FFTs of Figures \ref{fig:fdl_100907_349}e-f show broadband power
over the packet duration. In the hodograms of Figures \ref{fig:fdl_100907_349}g-j,
the electric field is polarized nearly perpendicular to the projection
of the magnetic field in to the antenna plane for most of the packet duration.
However, the angle between the magnetic field and the antenna plane is quite large, at 78$^\circ$.
Thus, the electric field amplitude may have attained values as high as $\sim$94 mV/m.

\begin{figure*}[ht!]
  \plotone{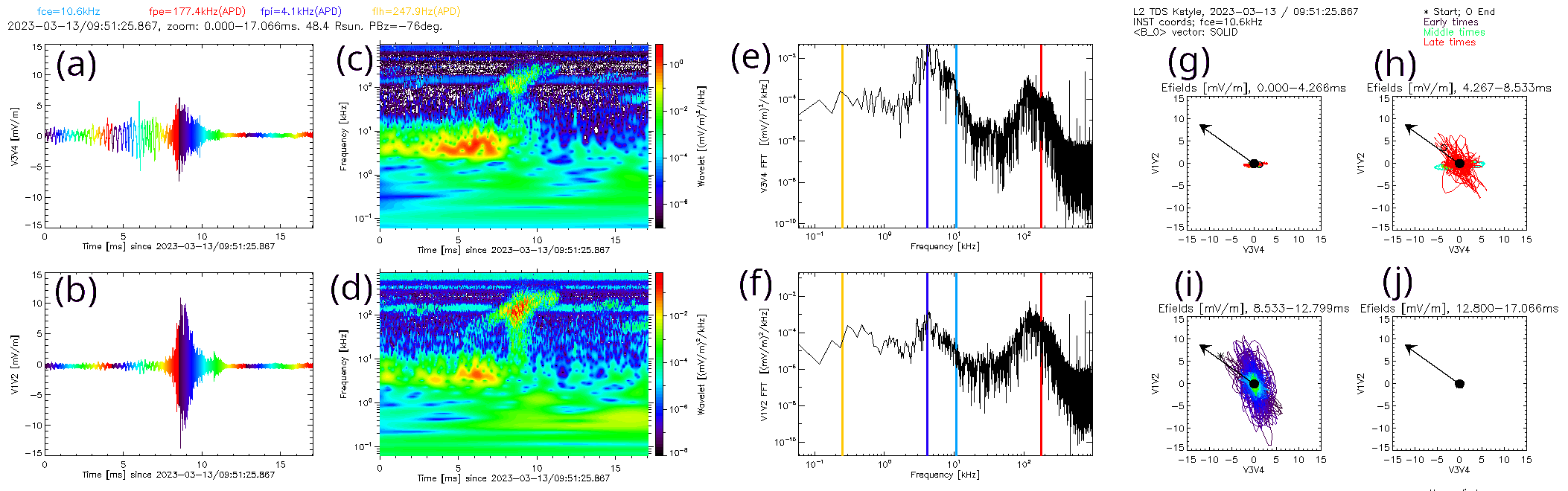}
  \caption{TDS burst showing an ascending-tone FDL after a longer packet with constant, lower frequency.
    The panel layout is the same as Figure \ref{fig:fdl_083326_980}.
    Characteristic frequencies: \flh$\sim$0.25kHz (gold), \fpi$\sim$4kHz (dark blue),
    \fce$\sim$11kHz (light blue), and average \fpe$\sim$180kHz (red; $\sim$400 \cmcube).
  \label{fig:fdl_095125_867_full}}
\end{figure*}

\begin{figure*}[ht!]
  \plotone{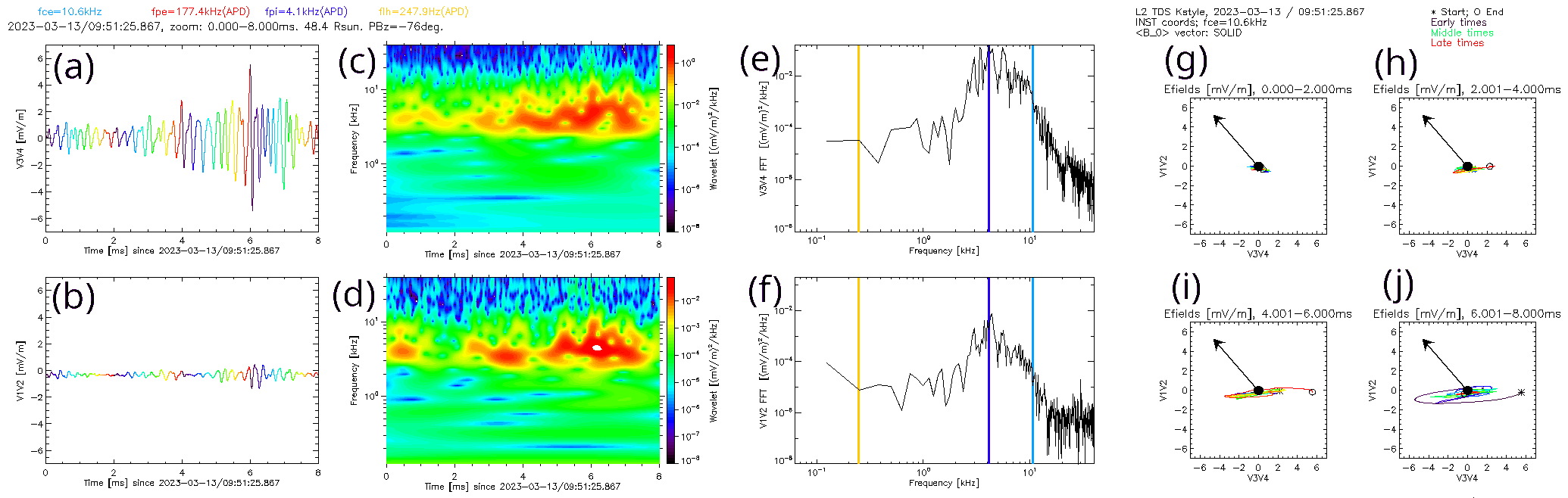}
  \caption{The lower-frequency wave packet of Figure \ref{fig:fdl_095125_867_full}, seen during a subset time range 0-8 ms.
    A low-pass filter at 40 kHz has been applied. The panel layout is the same as Figure \ref{fig:fdl_083326_980}.
  \label{fig:fdl_095125_867_0to8}}
\end{figure*}

\begin{figure*}[ht!]
  \plotone{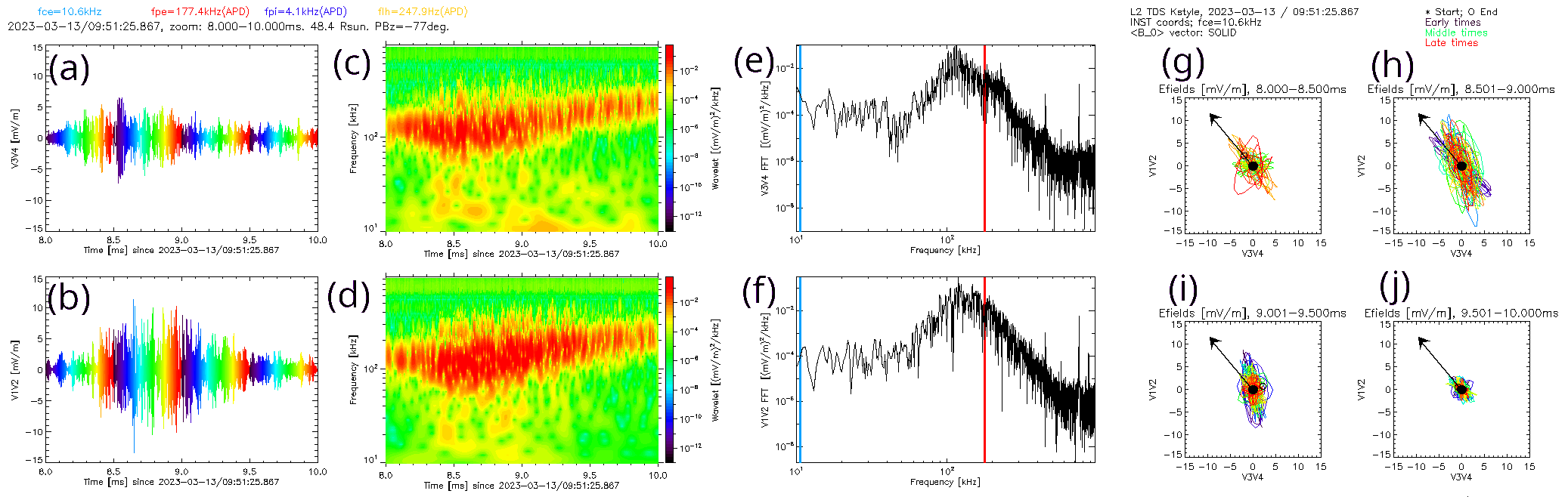}
  \caption{The ascending-tone FDL packet of Figure \ref{fig:fdl_095125_867_full}, seen during a subset time range 8-10 ms.
    A high-pass filter at 10 kHz has been applied. The panel layout is the same as Figure \ref{fig:fdl_083326_980}.
  \label{fig:fdl_095125_867_8to10}}
\end{figure*}

Figures \ref{fig:fdl_095125_867_full}-\ref{fig:fdl_095125_867_8to10} show two distinct wave modes
both occurring during a single TDS, recorded about 0.5 s before the burst of Figure \ref{fig:fdl_095126_381}.
The measurement consists of a longer-duration wave with a constant, lower frequency $\sim$\fpi \
(see Figure \ref{fig:fdl_095125_867_0to8})
immediately followed by a brief, ascending-tone FDL packet (see Figure \ref{fig:fdl_095125_867_8to10}).
The largest electric field magnitude ($\sim$14 mV/m) was measured during the FDL.
Figures \ref{fig:fdl_095125_867_full}a-b indicate that the two wave packets are polarized in different directions:
the lower-frequency packet is predominantly measured by antennas 3\&4, whereas
the FDL has slightly larger amplitudes in antennas 1\&2.
These differences in polarization may be more visible in Figures \ref{fig:fdl_095125_867_0to8}
and \ref{fig:fdl_095125_867_8to10}.

The data in Figure \ref{fig:fdl_095125_867_0to8} have been low-pass filtered at 40 kHz.
The vertical reference lines in the FFT panels (Figure \ref{fig:fdl_095125_867_0to8}.e-f)
indicate that the peak power is centered on \fpi, or 0.4\fce.
The hodograms in Figures \ref{fig:fdl_095125_867_0to8}.g-j show that the wave activity is oblique
to the quasi-static magnetic field projection.
However, like Langmuir waves, electrostatic ion acoustic waves are expected to be polarized parallel
to the quasi-static magnetic field.
Furthermore, lacking clear information about the solar wind velocity at this time,
we cannot estimate the Doppler-shifted frequency for ion acoustic waves.
However, although the wave frequency is within the whistler-mode range,
there is no matching magnetic component visible in the SCM channel (not shown)
and a whistler would have circular polarization.

The higher-frequency, ascending-tone FDL is shown in Figure \ref{fig:fdl_095125_867_8to10},
where the data have been high-pass filtered at 10 kHz.
This figure isolates the time range of 8-10 ms, in order to eliminate as much
of the lower-frequency wave as possible. The 5th and 95th percentile density values computed during the
FDL were $\sim$100 \cmcube \ and $\sim$950 \cmcube.
The hodograms in Figures \ref{fig:fdl_095125_867_8to10}.g-j
indicate that the wave power is primarily parallel to the projection of the quasi-static
magnetic field in the antenna plane.
The angle between the antenna plane and the magnetic field during this TDS burst is quite large, $\sim$76$^\circ$.
If the Langmuir wave polarization was fully parallel to the quasi-static magnetic field,
the electric field amplitude could have been as high as $\sim$63 mV/m.

\subsection{Narrowband Langmuirs (NBLs)} \label{subsec:nbls}

\begin{figure*}[ht!]
  \plotone{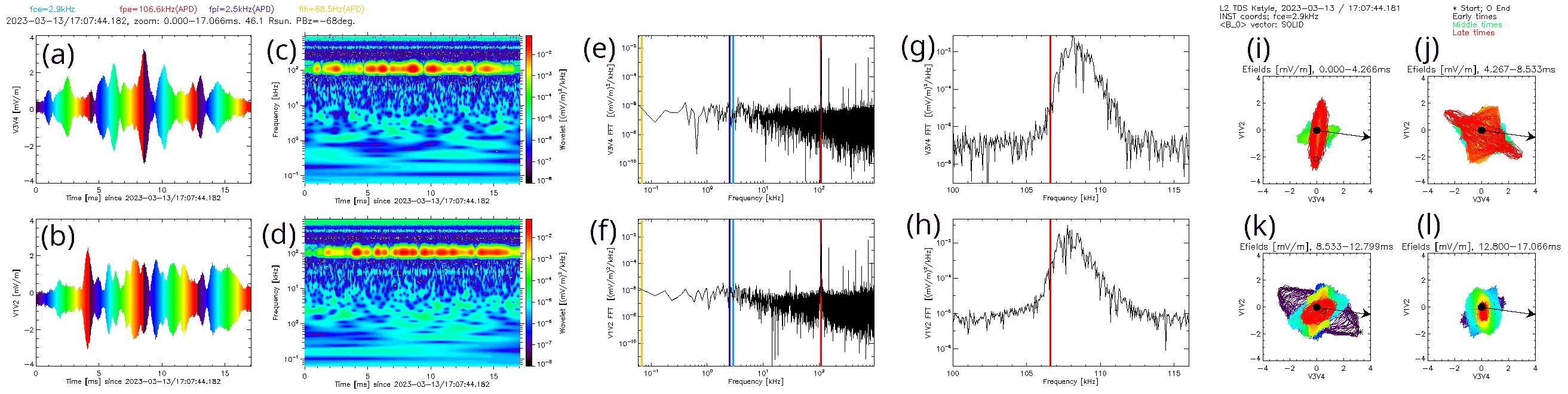}
  \caption{TDS burst presenting a modulated NBL with no readily discernible peaks besides that
    of the Langmuir itself. Panels shown: waveforms (a-b), wavelets (c-d), full FFTs with
    logarithmic frequency (e-f), FFTs with linear frequency scale zoomed in on the Langmuir
    peak (g-h), and hodograms (i-l). Characteristic frequencies are marked by vertical lines
    in the FFT panels: \flh$\sim$0.07kHz (gold), \fpi$\sim$2.5kHz (dark blue), \fce$\sim$2.9kHz (light blue),
    and average \fpe$\sim$107kHz (red; 140 \cmcube).
  \label{fig:nbl_170744_181}}
\end{figure*}

NBLs with steady frequencies occur throughout the event.
The largest amplitude wave packets often had rotating polarization, as illustrated in
Figure \ref{fig:nbl_170744_181}i-l,
where the electric hodograms show gradual or stepwise shifts in the direction of polarization.
Another common element in the NBLs is modulation:
rather than a single smoothly varying envelope, the wave packet exhibits clear, periodic amplitude modulation
at much longer periods than $2\pi/$\fpe, often on the order of a millisecond or less during our event.
Modulated signals were frequently
associated with splitting in the Langmuir FFT peaks and the presence of a visible peak at the modulation
frequency (typically referred to herein as a ``companion'' peak) in the FFT and/or wavelet.
An example of a modulated NBL without any apparent peak splitting or lower-frequency companion
is shown in Figure \ref{fig:nbl_170744_181}.
The maximum electric field magnitude in this example
is relatively modest, $\sim$4 mV/m in the antenna plane,
equivalent to $\sim$11 mV/m if the wave is polarized parallel to the magnetic field.
Visual inspection of the time series waveforms suggests a modulation frequency
on the order of 1kHz (one envelope peak per ms),
although no peak near this frequency is see in the wavelets (Figure \ref{fig:nbl_170744_181}.c-d)
or the FFTs (Figure \ref{fig:nbl_170744_181}.e-f).

\begin{figure*}[ht!]
  \plotone{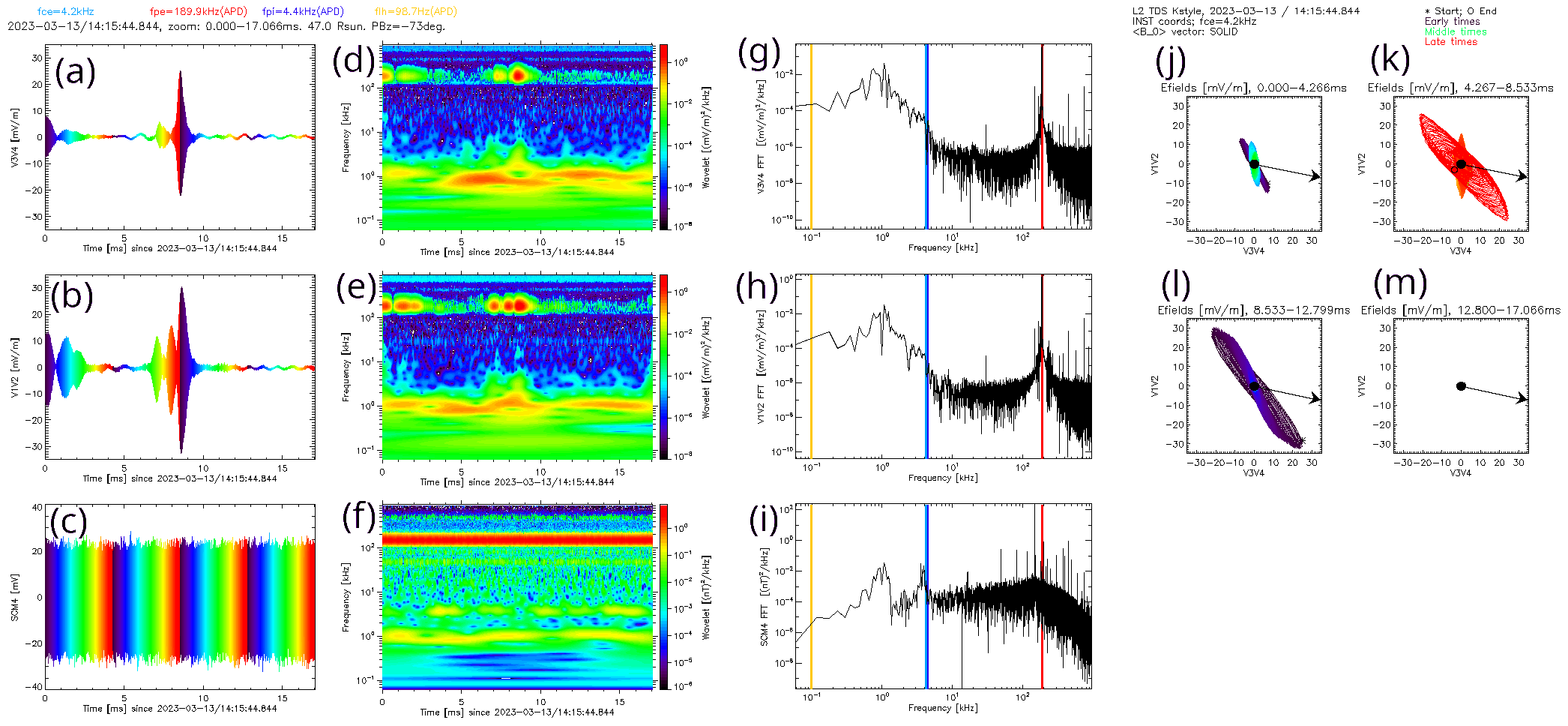}
  \caption{TDS burst on 2023-03-13 at 14:15:44.844, presenting a modulated NBL with a possible
    companion peak near \fpi \ and significant EM power near 1kHz. The peak near \fpi \ in the SCM
    spectra (panels f, i) is noise affecting many TDS bursts throughout the day, regardless
    of whether any matching power was seen in the electric field channels. Characteristic
    frequencies: \flh$\sim$0.1kHz (gold), \fpi$\sim$4.4kHz (dark blue), \fce$\sim$4.2kHz (light blue), and
    average \fpe$\sim$190kHz (red; 450 \cmcube).
  \label{fig:nbl_141544_844_full}}
\end{figure*}

\begin{figure*}[ht!]
  \plotone{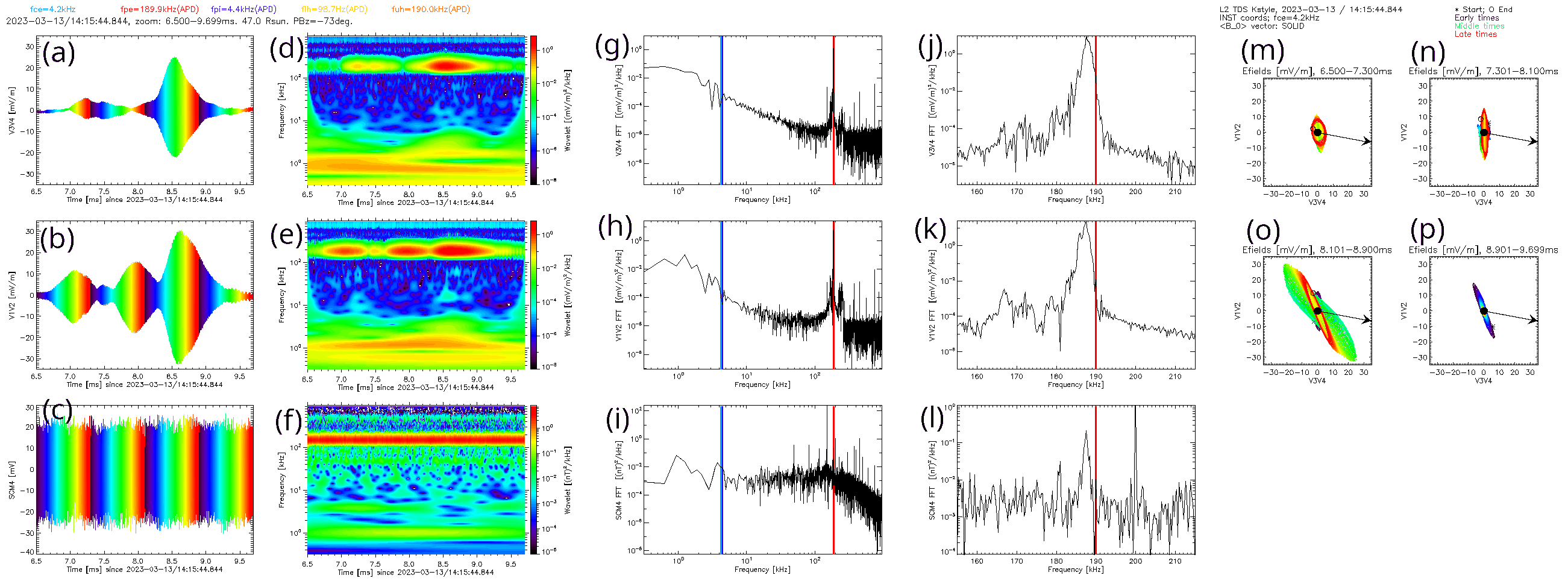}
  \caption{The same TDS burst as shown in Figure \ref {fig:nbl_141544_844_full}, but over a shorter
    time range (6.5-9.7 ms from the start of the burst).
    The panel layout is the same as Figure \ref{fig:nbl_141544_844_full}.
    Characteristic frequencies: \flh$\sim$0.1kHz (gold), \fpi$\sim$4.4kHz (dark blue), \fce$\sim$4.2kHz (light blue),
    and average \fpe$\sim$190kHz (red; 450 \cmcube). The peak near \fpe \ is powerful enough to be visible
    even in the SCM channel (panel l), consistent with the slow extraordinary or \zmode \ wave.
  \label{fig:nbl_141544_844_65to97}}
\end{figure*}

Modulated NBLs with no discernible lower-frequency companion peak are comparatively rare in our dataset.
The example in Figure \ref{fig:nbl_170744_181} may reflect the detection limits of the instrument,
e.g. if the companion power is too weak to appear above the noise or above other broadband power sources.
More typically, waves with a modulated envelope are accompanied by a lower-frequency companion.
Although the spectra of modulated packets do not always include clear, well-defined companion peaks at lower frequencies,
modulated \fpe \ envelopes are frequently accompanied at least by a bump or shoulder in the FFT,
or a slight color enhancement in the wavelet, between \fpi \ and $\sim$20kHz.
An example of this is presented in Figures \ref{fig:nbl_141544_844_full}-\ref{fig:nbl_141544_844_65to97}.
Here, the lower frequency companion $\sim$3-4 kHz, most visible during 6-10 ms in the wavelet
(Figure \ref{fig:nbl_141544_844_full}.d-e),
is obscured by additional power $\sim$1 kHz, which is electromagnetic.
EM power $\sim$1 kHz was a common feature in TDS bursts recorded during the radio burst $\sim$14:15.

One of the unique features of the example in Figures \ref{fig:nbl_141544_844_full}-\ref{fig:nbl_141544_844_65to97}
is the fact that the electric field signal at $\sim$\fpe ($\sim$190 kHz, corresponding to electron
density $\sim$450 \cmcube) is matched by a signal in the SCM channel (see Figure \ref{fig:nbl_141544_844_65to97}j-l),
consistent with the slow extraordinary, or \zmode, wave rather than a purely electrostatic Langmuir
\citep{krauss_varban_1989,bale_1998,graham_cairns_2013,larosa_2022}.
In comparison with the electric field FFT peaks, which are very clear, the SCM peak is only
a little more prominent than the surrounding noise. With a maximum electric field magnitude
of $\sim$40 mV/m in the antenna plane, corresponding to an upper bound of $\sim$130 mV/m
for a signal polarized parallel to the magnetic field,
this wave one of the largest observed throughout the day.
It is possible that other NBLs may have had magnetic field components as well,
but with amplitudes too low to be observed above the SCM noise without applying background subtraction,
such as the technique employed by \citet{larosa_2022} in their study of Langmuir / slow extraordinary mode waves.
Such corrections are beyond the scope of this study. However,
the fact that the observed \zmode \ wave is recorded during a \typethree \ radio burst
is consistent with the work of both \citet{larosa_2022} and \citet{graham_cairns_2013}.

\begin{figure*}[ht!]
  \plotone{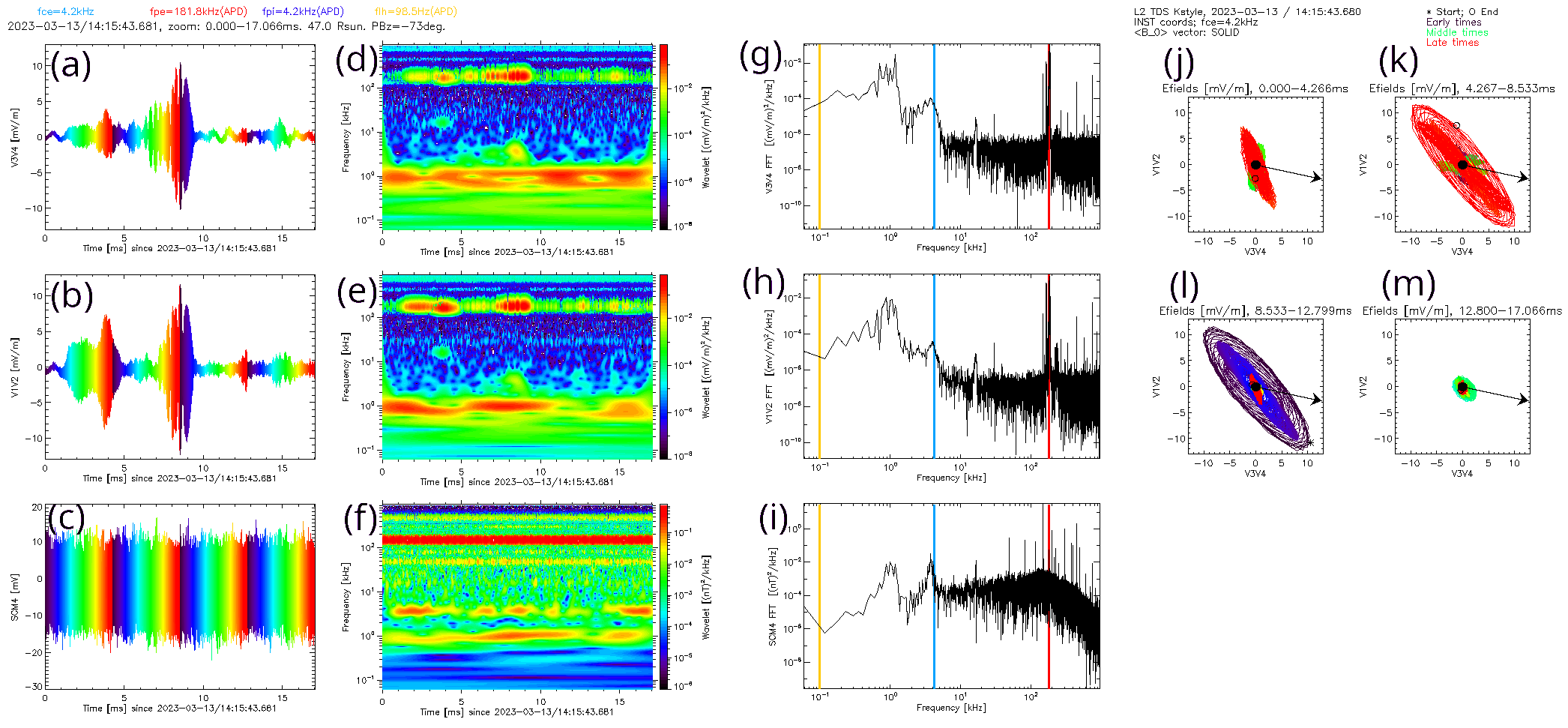}
  \caption{TDS burst on 2023-03-13 at 14:15:43.680, presenting a modulated NBL with two successive
    companion peaks at different frequencies in the electric field channels. The lowest-frequency
    peak near $\sim$1 kHz is due to an electromagnetic wave, which can be seen in the SCM FFT panel.
    The SCM peak near \fpi \ is a noise signal that affects numerous bursts throughout the day,
    regardless of whether there is any matching electric field power at that frequency.
    The panel layout is the same as Figure \ref{fig:nbl_141544_844_full}. Characteristic frequencies: \flh$\sim$0.1kHz (gold),
    \fpi$\sim$4.2kHz (dark blue, covered by \fce), \fce$\sim$4.2kHz (light blue), and average \fpe$\sim$182kHz
    (red; 410 \cmcube). The peak of the Langmuir packet is split with a frequency much larger
    than \fpi \ during 3-4 ms, whereas it is split with a frequency difference approximately
    equal to \fpi \ during 7-9.5 ms. These peaks can be seen clearly in both the wavelet and
    FFT panels. Each time range is presented individually in
    Figures \ref{fig:nbl_141543_680_3to4} and \ref{fig:nbl_141543_680_70to95}.
  \label{fig:nbl_141543_680_full}}
\end{figure*}

\begin{figure*}[ht!]
  \plotone{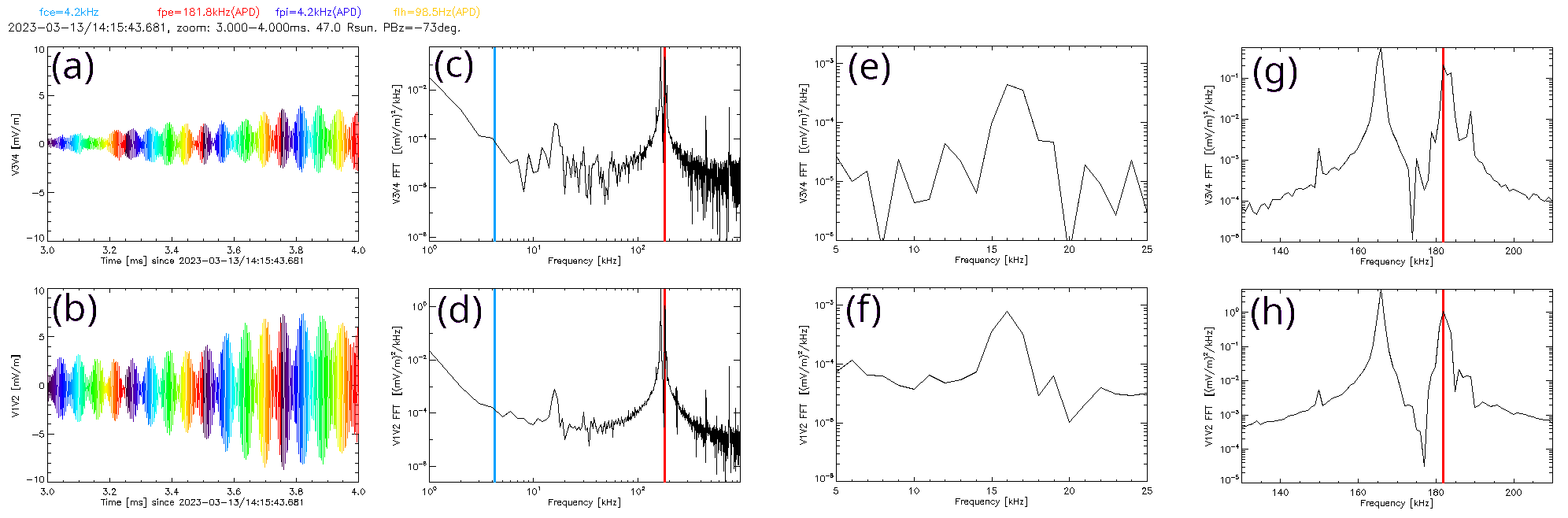}
  \caption{A time range 3-4 ms after the start of the burst in Figure \ref{fig:nbl_141543_680_full}.
    During this time, the Langmuir packet is accompanied by a companion $\sim$16 kHz,
    matching the width of the split in the Langmuir's FFT peak. Panels shown: waveforms (a-b),
    full FFT with logarithmic frequency scale (c-d), and linear-scaled FFTs zoomed in on the
    companion (e-f) and split Langmuir (g-h) peaks. The companion peak frequency of $\sim$16 kHz
    ($\sim$4 \fpi) matches the frequency difference between the split Langmuir peaks.
  \label{fig:nbl_141543_680_3to4}}
\end{figure*}

\begin{figure*}[ht!]
  \plotone{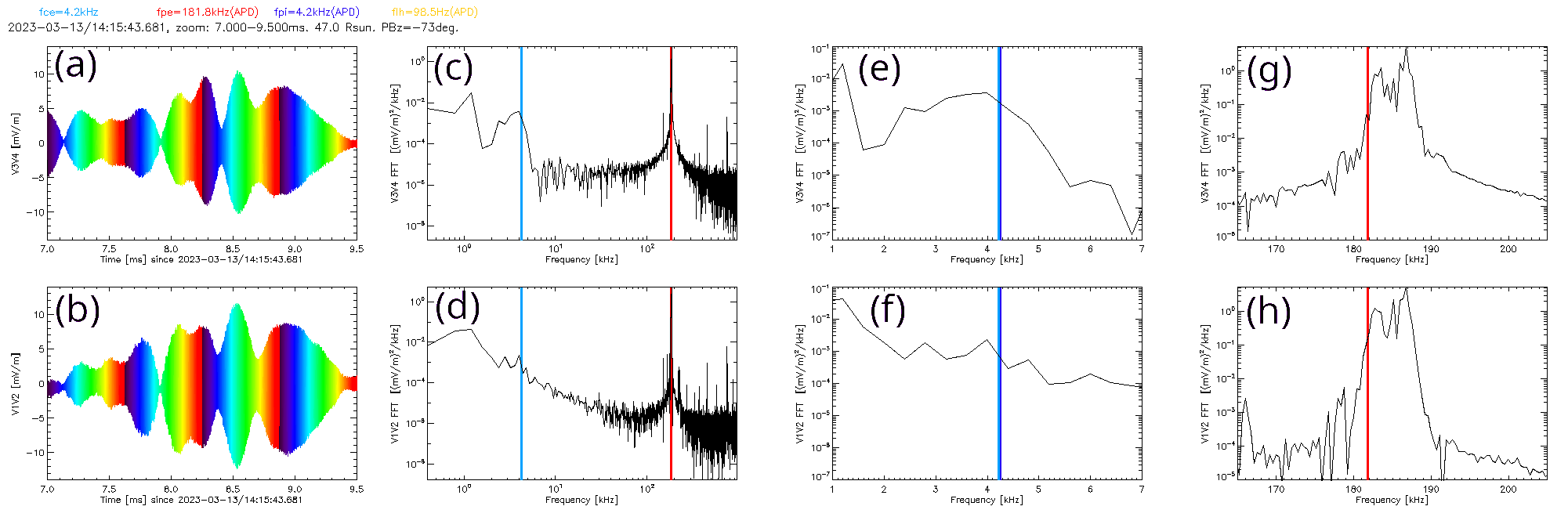}
  \caption{A time range 7-9.5 ms after the start of the burst in Figure \ref{fig:nbl_141543_680_full}.
    During this time, the Langmuir packet is accompanied by a companion $\sim$\fpi$\sim$4.2 kHz,
    matching the width of the split in the Langmuir's FFT peak. Panels shown:
    waveforms (a-b), full FFT with logarithmic frequency scale (c-d), and
    linear-scaled FFTs zoomed in on the companion (e-f) and split Langmuir (g-h) peaks.
    Although less clear to see than in Figure \ref{fig:nbl_141543_680_3to4}, here also
    the companion peak $\sim$\fpi seems to match the frequency difference between the split Langmuir peaks.
  \label{fig:nbl_141543_680_70to95}}
\end{figure*}

Figures \ref{fig:nbl_141543_680_full}-\ref{fig:nbl_141543_680_70to95} present a
Langmuir packet at \fpe$\sim$182 kHz ($\sim$410 \cmcube) that exhibits modulation and splitting 
associated with a lower-frequency wave packet during the two intervals with
the strongest electric field signals.
An overview of the TDS burst is shown in Figure \ref{fig:nbl_141543_680_full}.
During a time range of 3-4 ms from the start of the burst, the NBL is accompanied by a peak of $\sim$16 kHz.
During the time range 7-9.5 ms, the NBL is accompanied by a peak near \fpi$\sim$4.2 kHz.
These companion peaks can be seen in the wavelets (Figure \ref{fig:nbl_141543_680_full}d-e)
and FFTs (Figure \ref{fig:nbl_141543_680_full}g-h).
We isolate these two time periods (3-4 ms and 7-9.5 ms) in Figures \ref{fig:nbl_141543_680_3to4} 
and \ref{fig:nbl_141543_680_70to95}, respectively.
In each case, the frequency of the observed companion peak matches the difference between
the two Langmuir peaks, roughly yielding 182 kHz = 166 kHz + 16 kHz during 3-4 ms and
187 kHz = 183 kHz + 4 kHz during 7-9.5 ms. This is consistent with previous observations
of three-wave decay in \typethree \ radio bursts
\citep{thejappa_macdowall_2020_decay,thejappa_macdowall_2021}.
The maximum electric field measured in the antenna plane was $\sim$15 mV/m, equivalent to $\sim$45 mV/m
if the wave was perfectly parallel to the magnetic field.
Like the example in Figures \ref{fig:nbl_141544_844_full}-\ref{fig:nbl_141544_844_65to97},
the TDS burst shown in Figures \ref{fig:nbl_141543_680_full}-\ref{fig:nbl_141543_680_70to95}
includes electromagnetic power $\sim$1 kHz, most clearly seen in the FFT panels
(\ref{fig:nbl_141544_844_full}i and \ref{fig:nbl_141543_680_full}i).
Both bursts were recorded at $\sim$14:15, when the radio observations in
Figure \ref{fig:icme_overview}d show that a \typethree \ radio burst had drifted down to the local plasma frequency.

\begin{figure*}[ht!]
  \plotone{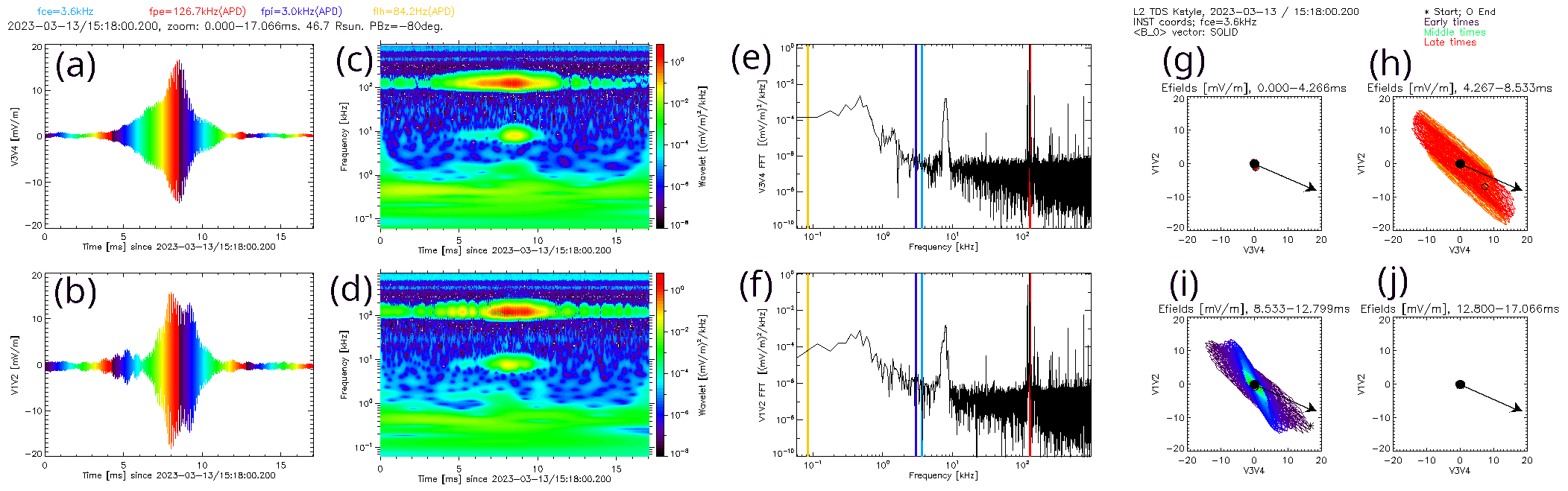}
  \caption{TDS burst on 2023-03-13 at 15:18:00.200, presenting the modulated NBL
    that is shown in Figure \ref{fig:lang_overview}e.
    The panel layout is the same as Figure \ref{fig:nbl_170744_181}.
    Here, the Langmuir peak split (subsequently highlighted in Figure \ref{fig:nbl_151800_200_spliced_ffts}j-l)
    clearly matches the frequency of the companion peak.
    EM power may be present at 1 kHz, but the signal in the SCM FFT
    (see Figure \ref{fig:nbl_151800_200_spliced_ffts}f) is ambiguous.
    Characteristic frequencies: \flh$\sim$0.08 kHz (gold), \fpi$\sim$3 kHz (dark blue),
    \fce$\sim$4 kHz (light blue), and \fpe$\sim$\fuh$\sim$127 kHz ($\sim$200 \cmcube).
  \label{fig:nbl_151800_200_basic}}
\end{figure*}

\begin{figure*}[ht!]
  \plotone{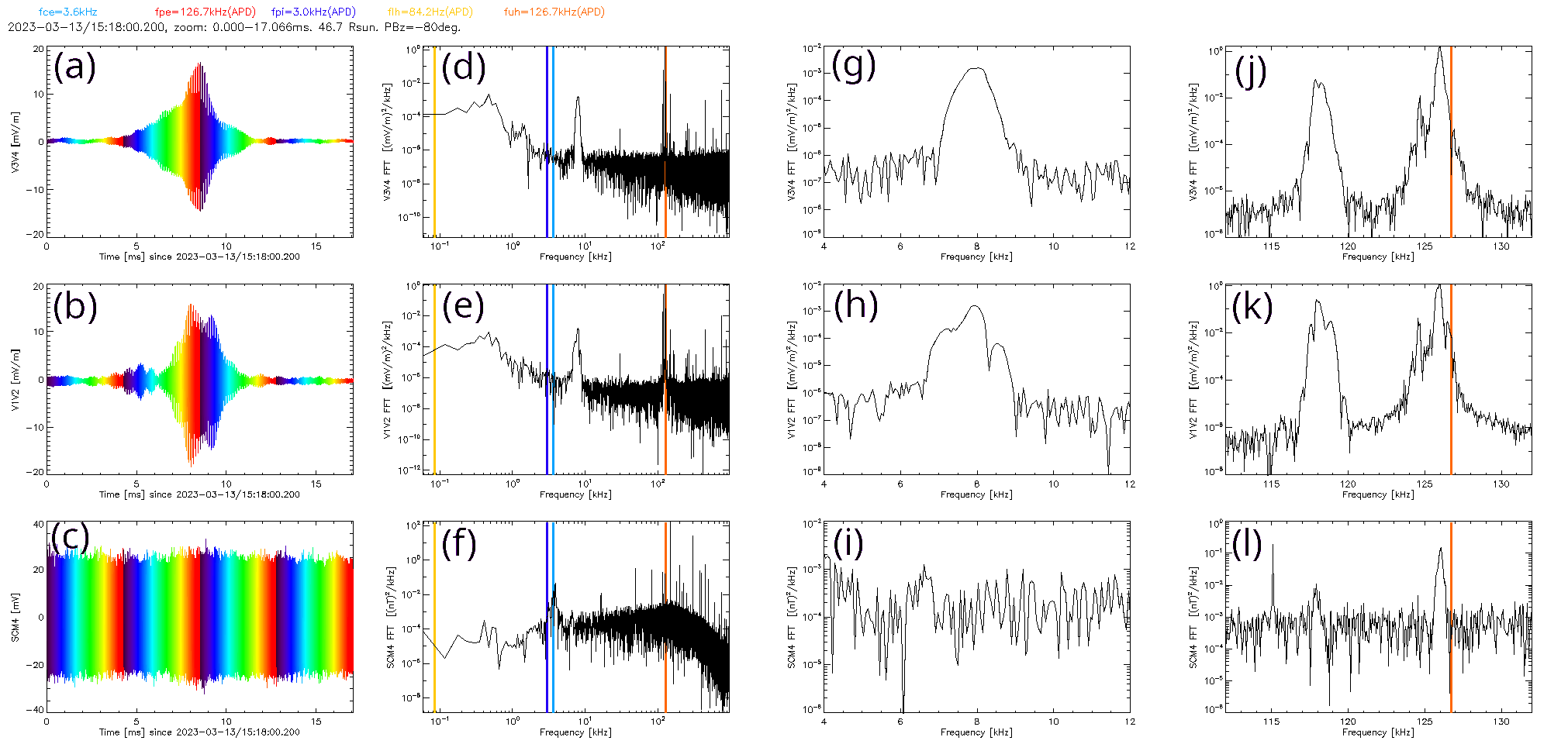}
  \caption{highlights the FFT data corresponding to the TDS burst in Figure \ref{fig:nbl_151800_200_basic}.
    Panels shown: two electric field and one SCM waveform (a-c), log-scaled FFT (d-f),
    and linear-scaled FFTs of the companion (g-i) and split $\sim$\fpe (j-l) peaks.
    This is a particularly clear example with a split frequency near 8kHz (\fpi $\sim$ 3kHz),
    which well matches the difference between the high-frequency peaks seen in panels (j-l).
    The split peaks can even be just barely discerned in the SCM channel in panel (l),
    although no companion peak is visible in panel (i).
  \label{fig:nbl_151800_200_spliced_ffts}}
\end{figure*}

Figures \ref{fig:nbl_151800_200_basic}-\ref{fig:nbl_151800_200_spliced_ffts}
show the same TDS burst as in Figure \ref{fig:lang_overview}e.
This wave had maximum electric field magnitude $\sim$18 mV/m in the antenna plane,
corresponding to an upper bound of $\sim$136 mV/m for a wave polarized parallel to the magnetic field.
The split peaks near \fpe $\sim$126 kHz ($\sim$200 \cmcube) have a frequency difference that matches the frequency
of the companion peak (126 kHz = 118 kHz + 8 kHz), again consistent with three-wave decay.
The companion peak $\sim$8 kHz is clearly visible
in the electric field FFTs of Figures \ref{fig:nbl_151800_200_basic}e-f
and \ref{fig:nbl_151800_200_spliced_ffts}g-h.
These split peaks near \fpe \ are visible in the SCM channel (see Figure \ref{fig:nbl_151800_200_spliced_ffts}l)
as well as the electric field channels (see Figures \ref{fig:nbl_151800_200_spliced_ffts}j-k),
consistent with \zmode \ waves undergoing nonlinear decay processes \citep{graham_cairns_2013}.
The low-frequency peak is only observed in the electric field,
consistent with an ion acoustic wave.

\subsection{Statistical Overview} \label{subsec:stats}

\begin{figure*}[ht!]
  \plotone{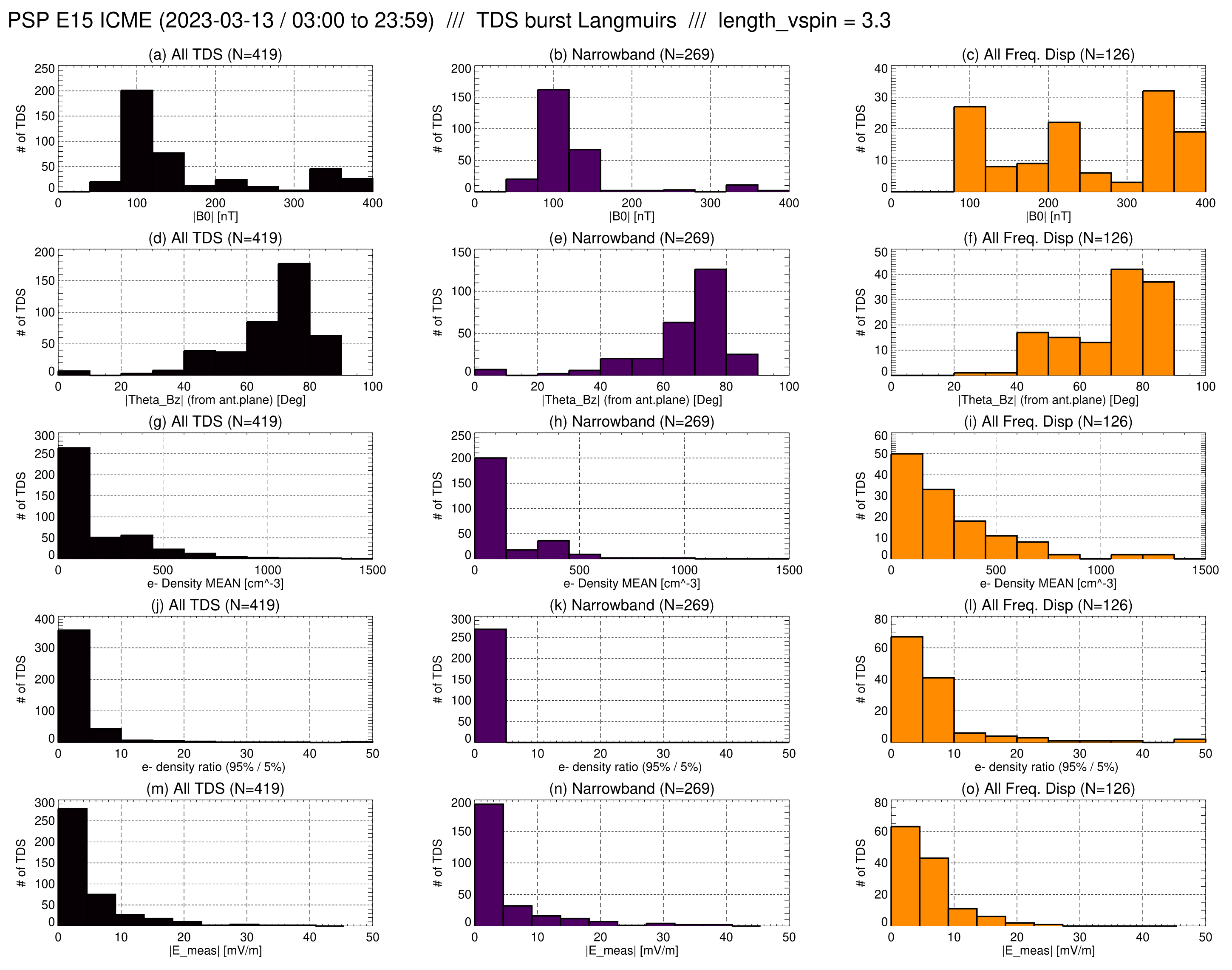}
  \caption{Histograms associated with different Langmuir observations. Columns show all observations (left),
    NBLs only (center), or FDLs only (right). Each row highlights a different variable.
    Panels (a-c): mean quasi-static magnetic field magnitude.
    Panels (d-f): absolute value of the angle of the magnetic field out of the antenna plane.
    Panels (g-i): mean electron density computed from wavelet spectra using the Autoplot digitizer tool.
    Panels (j-l): ratio between the 95th and 5th percentile values of the electron density computed
    from the wavelet spectra. This ratio provides some measure of the variation seen in the electron density.
    Panels (m-o): Maximum magnitude of the antenna-plane electric field from the time series waveforms.
    All panels in a given row have identical x-axes, but the range of the y-axes may differ.
  \label{fig:hgrams}}
\end{figure*}

Key properties of the different Langmuir types are summarized in Figure \ref{fig:hgrams}.
The first column shows results for all Langmuirs,
while the second (third) column shows results only for NBLs (FDLs).
Histograms of the mean magnetic field magnitude (Figure \ref{fig:hgrams}a-c)
indicate that the majority of TDS bursts occurred when the magnitude was less than $\sim$150nT.
This is especially true for the NBLs, whereas the FDLs cover a larger range of magnitudes.

Histograms of the angle of the mean magnetic field out of the antenna plane (Figure \ref{fig:hgrams}d-f)
show that most TDS bursts were recorded when the field was at least 60$^\circ$ out of the antenna plane.
Nearly all TDS bursts occurred when the field was at least 40$^\circ$ out of the plane.
As discussed in Section \ref{sec:data}, for waves linearly polarized along the quasi-static magnetic field,
the electric field magnitude is $|E| = E_{meas} / \cos{\theta_B}$.
Thus, when $\theta_B \geq 40^{\circ}$,
the electric field magnitudes are underestimated by at least a factor of 1.3.
Alternatively, the TDS burst measurements may highlight contributions from perpendicular electric fields,
consistent with previous observations of three-dimensional structure in Langmuirs
\citep{malaspina_ergun_2008}.
We have also shown two examples of likely \zmode \ waves, which are known to have
finite electric field components perpendicular to the quasi-static magnetic field.

Histograms of the electron density, determined from \fpe, are shown in Figure \ref{fig:hgrams}g-l.
Mean electron density is shown in Figure \ref{fig:hgrams}g-i, while Figure \ref{fig:hgrams}j-l
shows the ratio of the 95th percentile to 5th percentile values of the electron density.
This ratio serves as a metric for the change in electron density indicated by changes in \fpe;
unsurprisingly, the ratio is nearly 1 for NBLs but can reach very high values for the FDLs.
The bulk of FDLs, however, were characterized by electron density ratios less than 10,
corresponding to a maximum density change as high as a factor of two per ms.

\section{Discussion and Conclusions} \label{sec:summary}

The TDS bursts we have presented in Section \ref{sec:observations}
represent only a small fraction of the Langmuir wave packets measured during the ICME.
We have highlighted two general classes:
FDLs, whose frequencies may drift up or down, and NBLs.
Assuming that these waves occurred at the local \fpe \ allows us to estimate
the corresponding electron density, as plotted in Figure \ref{fig:icme_overview}e,
while the rapid density changes suggested by the drifting
frequencies are indicated by the 95th to 5th percentile density ratios
in Figure \ref{fig:icme_overview}.f.
While both FDLs and NBLs may occur at similarly large values of electron density throughout the ICME,
the density ratios of the FDLs are often a factor of 5,
consistent with density change rates as high as 200\% per ms.
At their first significant appearance at 08:33, about 80 minutes after the passage of the IP shock preceding the
ICME, the FDLs appear in particularly heavy concentration.
After this, they appear intermittently throughout the rest of the day.
The peak electric field amplitudes presented in Figure \ref{fig:icme_overview}.g 
show that the largest signals are associated with the NBLs.
These cases sometimes exhibit signatures consistent with ESD.
NBLs are observed for more than three hours ahead of the ICME-driven shock,
including during the large \typethree \ solar radio burst that reaches
the PSP spacecraft shortly after 03:00.
Observations of Langmuir waves provide evidence of a positive slope in the electron distribution function,
commonly attributed to the presence of electron beams, which cannot be measured directly in this event.
Such beams could be due to trapped populations of solar energetic electrons swept along with the ICME,
to local acceleration processes, or, upstream of the ICME-drive shock, to shock-related acceleration.

\citet{ergun_2008}, studying STEREO observations of Langmuirs at $\sim$1 AU,
observed a slight drop (increase) in frequency $\sim$3\% at the onset (conclusion)
of high-intensity Langmuir packets, supporting the
interpretation that the packet was confined to a density cavity.
\citet{malaspina_2010} utilized long-duration (130 ms), high-resolution STEREO measurements of
Langmuir waves to infer plasma density. With these measurements, they estimated the spectral
index of turbulent density fluctuations in a higher frequency range than hitherto had been accessible
from direct plasma measurements. Although our work also derives electron density from the observed
Langmuir wave frequency, the WFCs we examine are much more brief ($\sim$17 ms) than those of
\citet{malaspina_2010}.
We focus on very large (factors of $\sim$ 2-10), rapid, $\sim$ monotonic increases or decreases in density
indicated by changes in the Langmuir frequency over the duration of the packet
(generally a few ms; see Figure \ref{fig:hgrams}.l).

The three-dimensional TDS electric field measurements from STEREO have also been utilized to measure
the fraction of electric field power perpendicular to the qusi-static magnetic field in a study of
Langmuir waves concurrent with \typethree \ radio bursts \citep{malaspina_2011}.
Perpendicular electric field components were found to be proportionally larger
when associated with larger electron beam speeds.
Three-dimensional electric field measurements are not available from PSP,
so it is not possible to determine the wave polarizations definitively.
When perpendicular components are present, however, they are usually evident
in two-dimensional hodograms in the antenna plane.

Rapid changes in frequency have recently been observed to occur in ion acoustic waves in the solar
wind near the Sun \citep[IAWs;][]{malaspina_2024}. In contrast to earlier reports of
frequency-dispersed waves near IP shocks \citep{cohen_2020,davis_2021},
these IAWs were found to arise in the solar wind without any obvious association to large-scale structures.
Detected in WFCs from the DFB instrument PSP, the frequencies of these IAWs could drift either up or down,
with typical changes of a few factors occurring over timescales less than one second.
The authors proposed that cold, impulsive ion beams could cause frequency drift in the IAWs
\citep{malaspina_2024}. Similar to these frequency-dispersed IAWs,
the FDLs we found in PSP's TDS observations could exhibit either rising or falling tones.
However, the FDL wave packets rarely persisted over the entire TDS burst duration ($\sim$17ms).
Assuming that the measured frequencies were equal to \fpe, we computed the corresponding electron densities
and found that the density generally changed by up to a factor of two per ms.
Matching particle measurements are not available on such brief timescales
to assess possible sources of the FDL frequency drift.

In addition to these novel observations of FDLs, 
we also observed signatures of electrostatic decay (ESD) in many NBLs, 
especially in association with the local \typethree \ radio burst $\sim$14:15.
These signatures consisted of split peaks near \fpe, where the frequency difference of the split
matched the lower frequency of a companion at or somewhat above \fpi, consistent with an ion acoustic wave.
In a burst with some of the largest NBL electric fields,
the split peaks near \fpe \ were seen in the single measured SCM component as well.
Note, however, that all data was presented in coordinate systems defined by the individual instruments;
the SCM component is not parallel to either of the electric field antenna pairs
\citep{malaspina_2016_fields_dfb}.
Furthermore, the SCM peaks, though clear, were not much larger than the background noise;
thus, it is possible that waves with smaller electric field signals might have magnetic components
that are below the noise level.
The SCM background subtraction described in \citet{larosa_2022}
might reveal additional EM waves during the ICME.
This is beyond the scope of the present study but could yield interesting results in future work.
Some NBLs were also accompanied by strong electromagnetic power near 1kHz.

In a detailed study of WFCs from STEREO, \citet{graham_cairns_2013}
identified examples of ESD with and without \zmode \ waves.
This was possible, despite STEREO's lack of a wave magnetic field measurements, because the wave
electric fields were measured in 3D; thus, contributions parallel and perpendicular to the
quasi-static field could be easily distinguished.
While electrostatic Langmuir waves are expected to be primarily parallel
to the quasi-static magnetic field, \zmode \ waves exhibit significant electric
field signals perpendicular to the magnetic field.
The presence of SCM peaks in two NBL examples presented here 
(one with, one without peak splitting and a low-frequency companion) suggests
possible presence of \zmode \ waves.
However, for the NBL without peak splitting but a peak in the SCM
(see Figure \ref{fig:nbl_141544_844_65to97}), we also cannot rule out the possibility that
the magnetic field component is due to the \typethree \ radio burst occurring
\insitu \ at the same time.

Observations from STEREO have recently provided evidence of Langmuir waves undergoing ESD
upstream of an IP shock \citep{thejappa_2022}
and in close association with \typethree \ radio bursts
\citep{thejappa_macdowall_2020_decay,thejappa_macdowall_2021}.
In our study, the strongest NBLs, accompanied by modulation and
companion peaks consistent with ESD, occurred $\sim$14:15, when a \typethree \ radio burst reached the local \fpe.
If parallel propagation is assumed, electric fields for some NBLs were over 100 mV/m.
Many modulated NBLs also occur in close association with the small shock at 23:45.
However, their electric field magnitudes are much smaller, making companion peaks more difficult to identify
conclusively.
Deep inspection of the WFCs near the 23:45 shock is outside the scope of the present work.
This task will be deferred to a forthcoming paper devoted to waves observed
in the vicinity of shocks observed by PSP.

Recent studies have shown that the 2023-03-13 ICME itself was primarily directed towards PSP,
whereas other spacecraft observed only the driven shock or its flanks \citep{dresing_2025,wijsen_2025}.
Whether, or how, this impacts what waves modes and properties were observed remains to be seen.
In future, it would be particularly interesting to examine these data to see if similar Langmuirs and
\zmode \ waves appeared in the aftermath of the shock at other sites, or whether perhaps they only occurred
within the ICME itself, as measured by PSP.
Here we have focused solely on Langmuir waves recorded in TDS bursts recorded by the PSP FIELDS instrument,
with a particular focus on the FDLs.
To our knowledge, this is the first report of frequency drift in Langmuir waves and
provides evidence of extremely rapid changes in electron density that cannot otherwise be measured.

\begin{acknowledgments}
Support for this work was provided by NASA grant 80NSSC22K1014.
The FIELDS experiment on the PSP spacecraft was designed and developed
under NASA constract NNN06AA01C.
Data access and processing was performed using SPEDAS (daily bleeding edge version)
\citep{angelopoulos_2019_spedas}.
The analysis also benefited from the wavelet codes of L. B. Wilson III \citep{wilson3_2021_software}
and the digitizer tools in Autoplot (\url{https://autoplot.org}) \citep{faden_2010_autoplot,sulaiman_2021}.
The authors are grateful to S. Elliott and J. Faden
for their expert assistance in the use of Autoplot.
The authors wish to thank the PSP instrument teams for providing unique and valuable datasets to
the global science community. Special thanks are due to K. Goetz, J. Halekas,
R. Livi, M. Moncuquet. M. Pulupa, and C. Cohen for guidance regarding the data.
\end{acknowledgments}

\begin{contribution}



EMLH processed and analyzed the data, prepared the figures, and was responsible for
writing and submitting the manuscript.
CAC obtained funding, participated in interpretation of the analysis, and
edited the manuscript.

\end{contribution}

\software{SPEDAS \citep{angelopoulos_2019_spedas},
          Autoplot (\url{https://autoplot.org}) \citep{faden_2010_autoplot,sulaiman_2021},
          Space Plasma Missions IDL Software Library \citep{wilson3_2021_software}
          }


\appendix

\section{Shock at 23:45 on 2023-03-13} \label{apdx:baby_shock}

The shock that occurred at 23:45:40 (see Figure \ref{fig:icme_overview}) was rather weak,
with downstream-to-upstream ratios of $\sim$1.45 (magnetic field magnitude), 1.31 (SPAN-ion velocity),
and 1.36 (QTN electron density).
From \citet{jebaraj_2024_ipshock}, the equivalent ratios for the ICME-driven shock at $\sim$07:13
were 1.55 (magnetic field magnitude), 5.4 (bulk velocity), and 4 (density).
The 07:13 shock was found to be quasi-parallel (shock angle $\sim8^\circ$ ) and
exceptionally fast (shock speed $\sim$2800 km/s), with an \Alfvenic \ Mach number $\sim$9
\citep[Table 1,][]{jebaraj_2024_ipshock}.

For the 23:45 shock, we performed minimum variance analysis (MVA) on the magnetic field measurements and
Rankine-Hugoniot analysis (RHA) on the magnetic field, SPAN-ion velocity, and QTN electron density.
The MVA shock normal in RTN coordinates was (0.825, 0.507, 0.251);
thus, the shock angle was 47$^\circ$ with respect to the upstream magnetic field.
Comparison of the MVA eigenvalues yielded ratios of 8 (maximum to intermediate) and 4 (intermediate to minimum),
while requiring continuity of flow yielded a shock speed of 750 km/s and \Alfvenic \ Mach number of 1.3.
In contrast, RHA yielded a shock normal of (0.512, 0.819, 0.259) in RTN coordinates, shock angle 71$^\circ$,
and a shock speed of 316 km/s.
However, this leads to an \Alfvenic \ Mach number that is clearly unphysical at only 0.4.
While RHA is usually a more reliable method of determining shock properties than MVA,
the analysis may have been hindered by the difficulty of obtaining particle measurements
in the aftermath of the ICME.
More detailed investigation of the 23:45 shock is beyond the scope of the present study, however,
and will be reserved for a subsequent paper.


\bibliography{autoplot.bib,e15_icme.bib,helio4cast.bib,
  langmuirs.bib,psp_antenna_length.bib,psp_mission.bib,
  psp_wake_waves.bib,solar_orbiter_mission.bib,
  spedas.bib,waves_and_shocks.bib,lbwilson3_software.bib}{}
\bibliographystyle{aasjournalv7}



\end{document}